\documentclass[conference,compsoc]{IEEEtran}
\usepackage[utf8]{inputenc}
\usepackage{xspace}
\usepackage{graphicx}
\usepackage{float}
\usepackage{cuted}
\usepackage{subcaption}
\usepackage{pgfplots}
\usepackage{amsthm}
\usepackage{amsmath}
\usepackage{amssymb}
\usepackage{booktabs}
\usepackage[nocompress]{cite}
\usepackage[colorlinks=false, pdfborder={0 0 0}, hidelinks]{hyperref}
\pgfplotsset{compat=1.16}
\usepgfplotslibrary[colorbrewer]
\usetikzlibrary{pgfplots.colorbrewer}
\usetikzlibrary{calc}
\definecolor{color1}{HTML}{0868ac}
\definecolor{color2}{HTML}{43a2ca}
\definecolor{color3}{HTML}{7bccc4}
\definecolor{color4}{HTML}{a8ddb5}
\definecolor{color5}{HTML}{ccebc5}
\definecolor{myPurple}{HTML}{7B3294}
\definecolor{myOrange}{HTML}{E66100}
\definecolor{myGreen}{HTML}{1B9E77}
\definecolor{myRed}{HTML}{D7191C}

\newtheorem{proposition}{Proposition}
\newtheorem*{proofsketch}{Proof Sketch}
\newtheorem{definition}{Definition}

\begin{document}
\sloppy

\title{Biometric Authentication Mechanisms}

\author{
\IEEEauthorblockN{Dor Malka}
\IEEEauthorblockA{Technion\\
dm29@campus.technion.ac.il}
\and
\IEEEauthorblockN{Ittay Eyal}
\IEEEauthorblockA{Technion\\
ittay@technion.ac.il}
}

\maketitle

\begin{abstract}
Modern authentication commonly uses \emph{biometric credentials} such as fingerprints and faces: 
a sensor evaluates each scan and accepts if its score exceeds a \emph{match threshold}. 
A large body of work improves sensor accuracy but sets this threshold heuristically. 
Recent work studies \emph{authentication mechanisms} that combine credentials to maximize the probability of accepting the user and rejecting the attacker. 
But it treats every credential as \emph{atomic}: presented correctly or not, like a password. 

We model authentication mechanisms with both biometric and atomic credentials. 
For a single-attempt mechanism that uses a biometric credential alone, threshold optimization yields only marginal improvements. 
However, when biometrics are combined with other credentials or used across multiple attempts, threshold optimization becomes consequential.
We prove that a mechanism combining an atomic credential with an optimal-threshold biometric one is better than a mechanism using only the atomic credential; this holds even if the biometric credential is extremely inaccurate. 
Next, we consider mechanisms allowing multiple attempts, as fingerprint readers commonly do. 
We find that each attempt's threshold should be different. 
Using public biometric datasets, we find that optimal thresholds can increase the success probability of multiple-attempt mechanisms by~72 percentage points compared to the heuristic threshold. 

Yet our survey of commercial sensors finds that almost none allow setting a specific threshold. 
Based on our results, manufacturers should change their interfaces so integrators can deploy optimal authentication mechanisms.
\end{abstract}

\section{Introduction}
\newcommand{\FAR}{\ensuremath{\textit{FAR}}\xspace}
\newcommand{\FRR}{\ensuremath{\textit{FRR}}\xspace}
\newcommand{\EER}{\ensuremath{\textit{EER}}\xspace}
\newcommand{\ANDintegration}{\ensuremath{
P^{\text{AND}}_{\text{success}}(t)
=
\bigl(1-\FRR(t)\bigr)
\Bigl(
P^{1}_{\text{safe}}
+
P^{1}_{\text{leak}}\bigl(1-\FAR(t)\bigr)
\Bigr)
}\xspace}
\newcommand{\ORintegration}{\ensuremath{
    P^{\text{OR}}_{\text{success}}(t)
=
\bigl(1-\FAR(t)\bigr)
\Bigl(
P^{1}_{\text{safe}}
+
P^{1}_{\text{loss}}\bigl(1-\FRR(t)\bigr)
\Bigr)
}\xspace}
\newcommand{\Psuccess}{\ensuremath{
P_{\text{success}}(t)=
\begin{cases}
P^{1}_{\text{safe}}, 
& t \le a_1, \\[10pt]

(P^{1}_{\text{safe}} + P^{1}_{\text{leak}})
- P^{1}_{\text{leak}}\,\dfrac{a_2 - t}{a_2 - a_1}, 
& a_1 < t \le u_1, \\[14pt]

\dfrac{u_2 - t}{u_2 - u_1}
\left[
(P^{1}_{\text{safe}} + P^{1}_{\text{leak}})
- P^{1}_{\text{leak}}\,\dfrac{a_2 - t}{a_2 - a_1}
\right],
& u_1 < t \le a_2, \\[16pt]

\dfrac{u_2 - t}{u_2 - u_1}
(P^{1}_{\text{safe}} + P^{1}_{\text{leak}}),
& a_2 < t \le u_2, \\[12pt]

0, 
& t > u_2
\end{cases}
}\xspace}
\newcommand{\contprobabilities}{
\begin{align*}
P^{2}_{\text{safe}}(t) &= 1 - \FAR(t) - \FRR(t) + \FAR(t) \cdot \FRR(t),\\
P^{2}_{\text{loss}}(t) &= \FRR(t)\bigl(1 - \FAR(t)\bigr),\\
P^{2}_{\text{leak}}(t) &= \FAR(t)\bigl(1 - \FRR(t)\bigr),\\
P^{2}_{\text{theft}}(t) &= \FAR(t) \cdot \FRR(t).
\end{align*}
}
Biometric credentials are increasingly adopted for access control, used in~81\% of smartphones and~70\% of financial banking services, mainly through face or fingerprint verification~\cite{most_smartphones_biometric,financial_biometric}. They rely on unique physical properties that make them difficult to forge~\cite{biometric_importance}. Biometric credentials are evaluated by a sensor that obtains a~\emph{sample}. It calculates a \emph{similarity score} between that sample and a~\emph{reference} stored in advance. Since a user is more likely than an attacker to produce a high score, the sensor outputs~\emph{accept} if the score exceeds a~\emph{match threshold} or \emph{reject} otherwise. This is in contrast to \emph{atomic credentials}, like passwords, which are evaluated according to a perfect match criterion. Those have a set probability of being \emph{lost}, or \emph{leaked} to an attacker.

Previous work~$(\S\ref{sec:related})$ analyzed biometric credentials in isolation, primarily focusing on reducing the \emph{False Acceptance Rate} and \emph{False Rejection Rate}~(\FAR, \FRR)~\cite{Anil1997,prabhakar2003,Cappelli2006}. Sarkar et al.~\cite{sarkar2020} suggest to set the threshold heuristically to obtain an Equal Error Rate (\EER, where~$\FAR = \FRR$). But these works do not analyze the integration of biometric credentials into an authentication mechanism. Other works analyze authentication mechanisms as predicates of credential possession~\cite{maram2024,mouallem2024,Eyal2021,Abhishek2013}, but treat all credentials as atomic. 

In this work, we study how to design \emph{optimal mechanisms}, mechanisms with the maximum probability of success given the credentials and their probabilities, including biometric credentials. We present a refined definition of the authentication problem with biometric credentials~$(\S\ref{sec:model})$. The system comprises an authentication mechanism and two principals: a~\emph{user} and an~\emph{attacker}. Each principal interacts with the mechanism by presenting credentials.

\begin{figure}[t]
\centering
\begin{tikzpicture}
\begin{axis}[
    scale only axis,
    width=0.8\columnwidth,
    height=0.35\columnwidth,
    xlabel={Matching Score},
    ylabel={Probability Density},
    xmin=0, xmax=1,
    ymin=0, ymax=4.2,
    xtick=\empty,
    ytick=\empty,
    grid=none,
    legend style={
        at={(0.5,-0.3)},
        anchor=north,
        legend columns=3,
        draw=black,
        fill=white
    },
]

\addplot[
    fill=blue,
    fill opacity=0.20,
    draw=none,
    forget plot
]
table [x=x, y=FRR] {gaussian_far_frr_data.txt}
\closedcycle;

\addplot[
    fill=red,
    fill opacity=0.20,
    draw=none,
    forget plot
]
table [x=x, y=FAR] {gaussian_far_frr_data.txt}
\closedcycle;

\addplot[blue, thick, mark=none]
table [x=x, y=user] {gaussian_far_frr_data.txt};
\addlegendentry{User}

\addplot[red, thick, mark=none]
table [x=x, y=attacker] {gaussian_far_frr_data.txt};
\addlegendentry{Attacker}

\addplot[black, dashed, thick, mark=none]
coordinates {(0.5,0) (0.5,4.2)};
\addlegendentry{Threshold}

\end{axis}
\end{tikzpicture}
\caption{User and Attacker score distributions with \FAR and \FRR areas appear in red and blue respectively.}
\label{fig:intro-fig}
\end{figure}
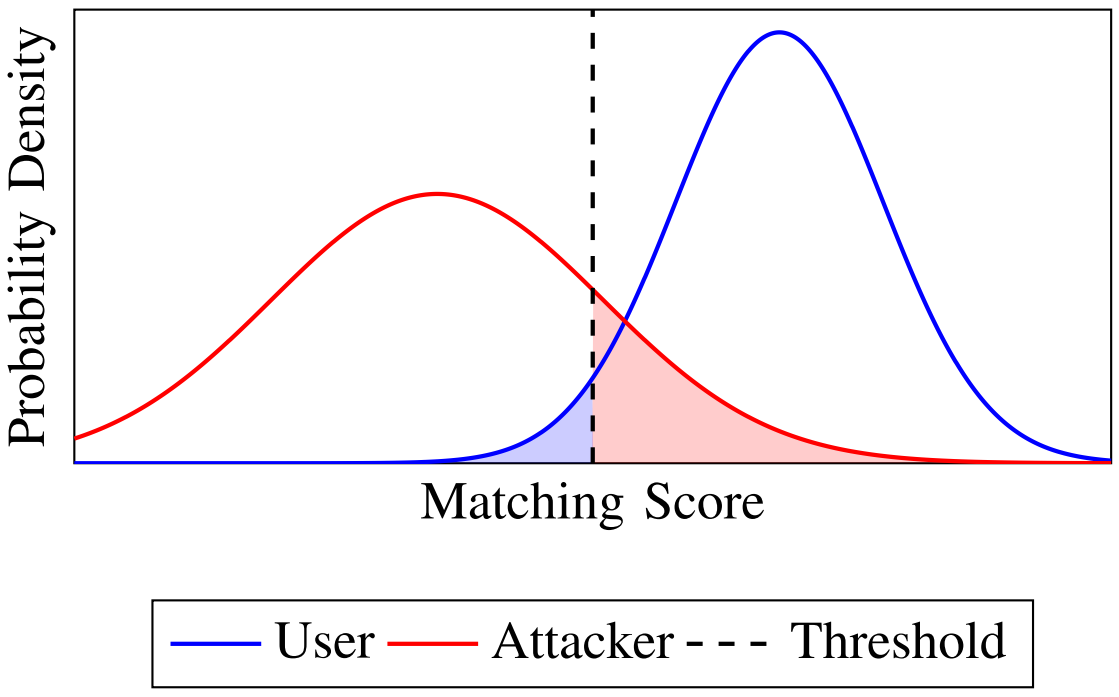

The scores obtained by comparing users' samples against the reference follow the \emph{genuine distribution}. The scores obtained by comparing attackers' samples against the reference follow the \emph{impostor distribution}. Consequently, the genuine distribution should be shifted toward higher matching scores compared to the impostor distribution (Figure~\ref{fig:intro-fig}). These distributions establish two fault probabilities that depend on the threshold. The~\FAR is the probability that the impostor score value is above the threshold~(red volume) and the~\FRR is the probability that the user's score value is below the threshold~(blue volume).

We parametrize our model using~\textit{LivDet2015}, a real-world dataset of fingerprints~$(\S\ref{sec:real_data})$~\cite{LivDet2015,LivDet2013,LivDet2011,LivDet2009}. We employ a standard fingerprint verification algorithm~\cite{sourceafis} to obtain the matching scores, and produce the genuine and impostor distributions under two attack scenarios. In the first, an attacker presents his own fingerprints, and the resulting distributions share a small overlapping area with an~\EER of~$3.8\%$. In the second, an attacker creates fake fingerprint samples using spoofing materials. These samples produce matching scores that closely resemble those of the user, increasing the~\EER to~$24.8\%$. We approximate the empirical distributions with uniform and quadratic distributions which we use for qualitative analysis.

To identify an optimal mechanism, we derive closed-form expressions for the mechanism's success probability, using first and second order approximations of both principals' biometric score distributions. We start by optimizing a single biometric credential mechanism~$(\S\ref{sec:mechanisms})$. Here, the mechanism success probability reduces to the probability that the credential is \emph{safe}, i.e., only the user can present the credential. We find the optimal threshold of the biometric credential and show that, in general, it differs from the commonly used~\EER threshold. However, evaluating this mechanism on the real data shows that optimizing the threshold yields only a small improvement over the~\EER threshold in both attack scenarios. This explains why, at first glance, the~\EER threshold is satisfactory.

The picture changes as we extend our analysis to mechanisms that use an atomic credential and a biometric credential~$(\S\ref{sec:two_cred})$. Those are prevalent in real-world authentication systems; for example, Google~\cite{google_passkeys_2023} assumes (1)~possession of a trusted device like a phone or computer (Atomic credential) and (2)~a biometric credential. We derive closed-form expressions for the mechanism's success probability and find the optimal threshold. Our analysis reveals that the optimal threshold of the biometric credential is not, in general, the same as the optimal threshold if used individually and differs from the~\EER. This difference arises as a function of the atomic credential fault probabilities. Moreover, the relative influence of the atomic and biometric credentials on the mechanism's success probability depends on their individual properties. In particular, as one credential becomes increasingly reliable, the mechanism success probability depends mainly on that credential. Evaluating these mechanisms under the spoofing attack scenario, we find that optimizing the threshold reduces the mechanism's failure probability by~20-72\% compared to the~\EER threshold. 

Motivated by this observation, we identify the conditions under which the integration of a biometric credential with an atomic credential enhances the mechanism's success probability. First, we show that when an atomic credential can only be \emph{safe} or \emph{stolen}~(only the attacker can present it), it is not worthwhile to use them both. This is because a mechanism that uses an atomic credential alone succeeds whenever the credential is safe, while any two-credential mechanism still succeeds only when this atomic credential is safe. So, we consider atomic credentials that can also be~\emph{leaked}, where both the user and attacker can present the credential, or \emph{lost}, where neither can present it. We introduce a necessary and sufficient condition we call \emph{asymptotic separability} of a biometric credential: the~\FAR converges to zero for matching scores above a given threshold, or the~\FRR converges to zero for matching scores below it. This assumption is reasonable since biometric sensors aim to distinguish between users and attackers. Suppose the atomic credential has non-zero probabilities for the \emph{safe} state and for at least one of \emph{loss} or \emph{leak}, and any probability of \emph{stolen}. We prove that every \emph{asymptotically separable} biometric credential that is optimally integrated with such an atomic credential, yields a mechanism whose success probability dominates that of the atomic credential mechanism.

Our analysis so far assumes a single authentication attempt. In practice, biometric mechanisms typically reuse a single fixed threshold~\cite{biocred_fixed_threshold}, even when they allow a principal to retry after a failed attempt, as in Apple and Samsung devices~\cite{apple_biometric,samsung_biometric}. We therefore extend our analysis to mechanisms that use a biometric credential only but allow multiple authentication attempts by each principal~$(\S\ref{sec:multiple_auth_attempts})$. While additional sampling opportunities increase the legitimate user's success probability, they also provide attackers with more opportunities. Under a bounded number of attempts, the mechanism succeeds if the user is accepted at least once while the attacker is rejected across all attempts. We derive closed-form expressions for the mechanism’s success probability and optimize the match thresholds for a given number of attempts~$k$. We find that the same threshold is optimal at every attempt, and that its value grows with~$k$. We evaluate this mechanism under a spoofing attack scenario. Reusing a threshold chosen without regard to the number of attempts, either the~\EER threshold or the single-attempt optimal threshold, reduces the mechanism's success probability as the number of attempts grows. Optimizing the threshold for the number of attempts reverses this: the success probability increases with the number of attempts and converges to one, reducing the failure probability by~$75\%$ compared to reusing the~\EER threshold with ten attempts.

However, instead of bounding the number of attempts we propose to consider the actual goals: the expected number of attempts until the mechanism accepts the user and the probability of success. We therefore present two constrained optimization problems: we maximize the success probability subject to a bound on the expected number of attempts, or minimize the expected number of attempts subject to a required success probability.
Unlike the unconstrained case, in both optimization problems the optimal thresholds differ at every attempt.

Every mechanism we analyze requires setting the biometric sensor's match threshold.
To assess whether commercial biometric sensors support threshold configuration, we review their specifications~$(\S\ref{sec:sensors_review})$. We examine 32 biometric device families from 21 manufacturers, covering different modalities, including fingerprints, face, iris, and palm recognition. Nine of these are capture only: they expose the biometric sample or the matching score to a host matcher, which creates privacy and hill-climbing risks. Of the 23 that make in-sensor decisions, only two permit setting a numeric match threshold. The others let the integrator select a target error rate within a predetermined range or a discrete security level, or offer no threshold control at all. However, setting a threshold is necessary but not sufficient for optimization: the integrator must also know the~\FAR and~\FRR functions to choose a threshold. Consequently, no surveyed sensor supports threshold optimization, limiting the deployment of optimal authentication mechanisms.

In summary~$(\S\ref{sec:conclusion})$, our contributions are both theoretical and practical: (1)~Formalization of the success probability function for authentication mechanisms using biometric and atomic credentials; (2)~Symbolic analysis of the optimal threshold for a mechanism using a biometric credential; (3)~A necessary and sufficient condition under which adding a biometric credential improves a mechanism’s success probability; (4)~Derivation of a mechanism's success probability with a bounded number of attempts; (5)~Formulation of constrained optimization problems balancing the mechanism's success probability and the expected number of attempts; (6)~Empirical evaluation on public biometric data under different-person and spoofing attacks; (7)~Survey showing that biometric sensor manufacturers do not allow for threshold configuration.

\section{Related Work}\label{sec:related}
\noindent
Authentication is a constant active and prominent research area, with prior work broadly categorized into two main aspects: credentials and mechanisms. Credentials are commonly manifested as passwords~\cite{password1979}, One-Time-Password (OTP)~\cite{otp2017}, physical devices~\cite{FIDO2021} or biometric features such as fingerprints, face recognition or iris~\cite{anil2004}. 

Extensive work has evaluated and improved the accuracy of biometric systems~\cite{Cappelli2006,Maio2002,Anil1997,LivDet2009,LivDet2011,LivDet2013,LivDet2015}. Prabhakar et al.~\cite{prabhakar2003} examine the tradeoff between two key error metrics of a biometric system, namely False Acceptance Rate~(\FAR) and False Rejection Rate~(\FRR). Sarkar et al.~\cite{sarkar2020} define the term Equal Error Rate~(\EER), the threshold where~\FAR and~\FRR are equal. They heuristically suggest it as the threshold for biometric credentials. However, these works do not define a success criterion for authentication mechanisms, nor do they explore how the presence of additional credentials can influence the optimal matching threshold of the biometric system. Hong et al.~\cite{hong1998} integrate fingerprint and face recognition, each one operates independently, using an \emph{AND mechanism}. They design a decision fusion protocol that makes a decision considering the~\FAR error metric only. However, they do not explore how one biometric credential affects the other for optimal usage, nor do they analyze the integration of biometric credentials along with other credential types within an authentication mechanism.

An authentication mechanism is a function that evaluates a set of credentials provided by a principal~\cite{Abhishek2013} and output accept or reject~\cite{MattBishop2004,schneider_auth_people}. Recent work has explored authentication mechanism defined as predicate of credential possession. Maram et al.~\cite{maram2024} study interactive authentication mechanisms, where the user and attacker interact with the authentication mechanism. Mouallem et al.~\cite{mouallem2024} compare mechanisms' success and aim to identify mechanisms with maximal success when composed of a large number of homogeneous credentials. Eyal~\cite{Eyal2021} analyzes mechanisms modeled as Boolean functions of the credentials. However, these works are partially applicable to our setting. While we adopt their mechanism's success definition and the way they define the credential possession states, they model biometric credentials as atomic credentials neglecting the tuneable threshold.

\section{Model}\label{sec:model}
\noindent
We formalize the authentication problem by specifying an execution and the system participants~$(\S\ref{sec:System_participants})$, credential types and their characteritics~$(\S\ref{sec:credentials})$, and the authentication mechanism and its success~$(\S\ref{sec:model_mechanism})$.

\subsection{System Participants}\label{sec:System_participants}
\noindent
The system comprises an authentication mechanism~$M$ and two principals: a user~$U$ and an attacker~$A$. In an execution~$E$, a principal~$P$ \emph{presents} a credential~$c_i$ to the mechanism by calling a random function \emph{present credentials} denoted by~$\textit{present}_P(i)$. We abstract away the concrete implementation of a credential and model only its presentation. The value of the~\emph{presentation function} determines whether a credential is available to a principal. The entry~$\sigma_i^P=1$ means that~$P$ successfully presented credential~$c_i$, and~$\sigma_i^P=0$ means that it is not. At the beginning of an execution~$E$, the system is parameterized such by an \emph{allocation function}. A credential is successfully presented with probability randomized by the allocation function denoted by~$\textit{allocate}_P(i)$.

\begin{definition}(Availability Vector)
    An \emph{availability vector} specifies, for each credential, whether it is successfully presented by a principal~$P$ or not. Denote by $\sigma^U$ \textit{and} $\sigma^A$ the availability vectors of the user and of the attacker, respectively.
    \begin{equation*}
    \sigma_i^P = \textit{present}_P(i)
    \end{equation*}
\end{definition}
The outcome of the presentation function determines whether~$\sigma_i^P=1$ or $\sigma_i^P=0$. A scenario~$\sigma$ is a tuple of availability vectors~$(\sigma^U, \sigma^A)$. 

\subsection{Credentials}\label{sec:credentials}
\noindent
A credential may correspond to secret data, such as a password or one time password~(OTP); a physical object, such as a phone or security key; or a biometric property, such as a fingerprint or face. We model these credentials as either \emph{atomic} or \emph{biometric}. Each credential can be either:~$\textit{Safe}$: Only available to the user, $\textit{Lost}$: Not available to either principal, $\textit{Leaked}$: Available to both principals, or~$\textit{Stolen}$: Only available to the attacker.
\subsubsection*{3.2.1}\label{sec:3.2.1}
Passwords, OTPs and security keys are credential types evaluated according to a perfect match criterion, namely, atomic credentials.
\begin{definition} (Atomic Credential)~For an atomic credential the allocation function~$\textit{allocate}_P(i)$ randomly draws the state probabilities of the credential, namely~$P_{\text{safe}}$, $P_{\text{loss}}$, $P_{\text{leak}}$ and~$P_{\text{stolen}}$.
\end{definition}
When a principal~$P$ presents an atomic credential~$c_i$, the presentation function ouputs~1 with probability~$P_{\text{safe}} + P_{\text{leak}}$ when allocated to the user and 0 with probability~$P_{\text{leak}} + P_{\text{stolen}}$ when allocated to the attacker.
\subsubsection*{3.2.2}\label{sec:3.2.2}
Alternatively, a credential may correspond to a biometric property, such as a fingerprint or face. The biometric sensor evaluates a measurement of the biometric property and produces a score~$s$. The user distribution~$f_U(s)$ denotes the score distribution of samples from the user, whereas the attacker distribution~$f_A(s)$ denotes the score distribution of samples from the attacker.
\begin{definition} (Biometric Credential) For a biometric credential, the user score distribution~$f_U(s)$, the attacker score distribution~$f_A(s)$, and the match threshold~$t$ define the presentation function~$\textit{present}_P(i)$. For each principal~${P\in\{U,A\}}$, the allocation function~$\textit{allocate}_P(i)$ draws a random score~$s$ from the distribution~$f_P(s)$. Thus
    \begin{equation*}
    s = \textit{allocate}_P(i)
    \end{equation*}
    \begin{equation*}
    \textit{present}_P(i) = \begin{cases}
        1 &  s \ge t \\
        0 & \text{otherwise}
    \end{cases}
    \end{equation*}
\end{definition}
We denote by~$\sigma_i$ the state of credential~$c_i$ in scenario~$\sigma$. 
The user and attacker distributions establish two error metrics:(1)~\FAR, the false acceptance rate, is the probability that the sensor outputs \emph{accept} for an attacker sample. We calculate it by integrating the attacker distribution from the match threshold to the maximum score, thus
\begin{equation}
    \label{eqn:FAR}
\FAR(t) = \int_{t}^{\infty} f_A[s] ds
\end{equation}
(2)~\FRR, the false rejection rate, is the probability that the sensor outputs \emph{reject} for a user sample. We calculate it by integrating the user distribution from the minimum score to the match threshold, thus
\begin{equation}
    \label{eqn:FRR}
\FRR(t) = \int_{-\infty}^{t} f_U[s] ds
\end{equation}
We use~\FAR and~\FRR to find the state probabilities of the biometric credential. The user has access to the biometric credential when the output of the biometric sensor is \emph{accept}, which occurs with probability~$1-\FRR(t)$. The attacker has access to the biometric credential when the output of the biometric sensor is \emph{accept}, which occurs with probability~$\FAR(t)$. Thus, the probabilities of the four states are
\begin{equation*}
    P_{loss} = \FRR(t) \cdot (1 - \FAR(t)),
\end{equation*}
\begin{equation*}
P_{leak} = \FAR(t) \cdot (1 - \FRR(t)),
\end{equation*}
\begin{equation*}
P_{stolen} = \FRR(t) \cdot \FAR(t), \textit{ and }
\end{equation*}
\begin{align}
P_{safe} &= 1-P_{loss}-P_{leak}-P_{stolen} \notag \\
&= (1 - \FAR(t)) \cdot (1 - \FRR(t)). \label{eqn:safe_prob}
\end{align}

\subsection{Mechanism}\label{sec:model_mechanism}
\noindent
An authentication mechanism~$M$ receives the~\emph{evaluation} of the presentation function~$\textit{present}_P(i)$ for each principal~$P$ and outputs a \emph{decision}.
\begin{definition} (Authentication Mechanism) An authentication mechanism $M$ is a predicate that takes as input:
\begin{itemize}
     \item~$\sigma^P$ the availability vector of a principal~$P$ in scenario~$\sigma$ (perhaps an empty vector, represented by~$\varnothing$).
\end{itemize}
and outputs either~1, meaning that the mechanism accepts the principal or~0, meaning that the mechanism rejects the principal.
\end{definition}

We are now ready to define the mechanism's success.
The mechanism is successful if it grants access to the user only. 
\begin{definition} (Mechanism Success) A mechanism~$M$ is \emph{successful} in a scenario~$\sigma$ if for a principal~$P$ and its availability vector~$\sigma^P$, the authentication mechanism decision~$\mathrm{decide}_M(\sigma^P)$ equals~1 for the user only over an execution~$E$, that is
\begin{equation*}
    \mathrm{decide}_M(\sigma^U)=1 \wedge \mathrm{decide}_M(\sigma^A)=0.
\end{equation*}
Otherwise, the mechanism is \emph{unsuccessful}.
\end{definition} 
The mechanism's \emph{success probability} is thus
\begin{equation*}
P_{\text{Success}}(M) =
\Pr\big[\mathrm{decide}_M(\sigma^U)=1 \wedge \mathrm{decide}_M(\sigma^A)=0\big].
\end{equation*}
For example, in an \emph{AND mechanism}~\cite{Eyal2021}, the mechanism grants access to a principal if and only if all credentials are available to the principal; thus,~$\mathrm{decide}_M(\sigma^P)=1$ if ~$\sigma^P_i$ equals~1 for every credential~$c_i$. In an \emph{OR mechanism}, the mechanism grants access to a principal if at least one credential is available to the principal; thus,~$\mathrm{decide}_M(\sigma^P)=1$ if ~$\sigma^P_i$ equals~1 for at least one credential~$c_i$.

\section{Real Data and Approximations}
\label{sec:real_data}
\noindent
We parameterize our model using~\textit{LivDet2015}, a real-world dataset~\cite{LivDet2015,LivDet2013,LivDet2011,LivDet2009}.
It contains multiple fingerprint scans of 200 users, acquired using different types of sensors, as well as multiple spoof samples produced for each user's fingerprints.
We divide each user's scans into reference scans and candidate scans. 
To score the fingerprint scan images, we use a standard fingerprint verification algorithm, namely~\textit{SourceAFIS}~\cite{sourceafis}. 
We compute a similarity score for each candidate scan by comparing it against every reference image, and retain the maximum value as the candidate's score~\cite{hong1998,Cappelli2006,max_score2009}.
For each of two attack scenarios, we produce histograms of genuine and impostor scores~\cite{Anil1997,Cappelli2006,Slob2005}, to obtain the empirical user and attacker score distributions.

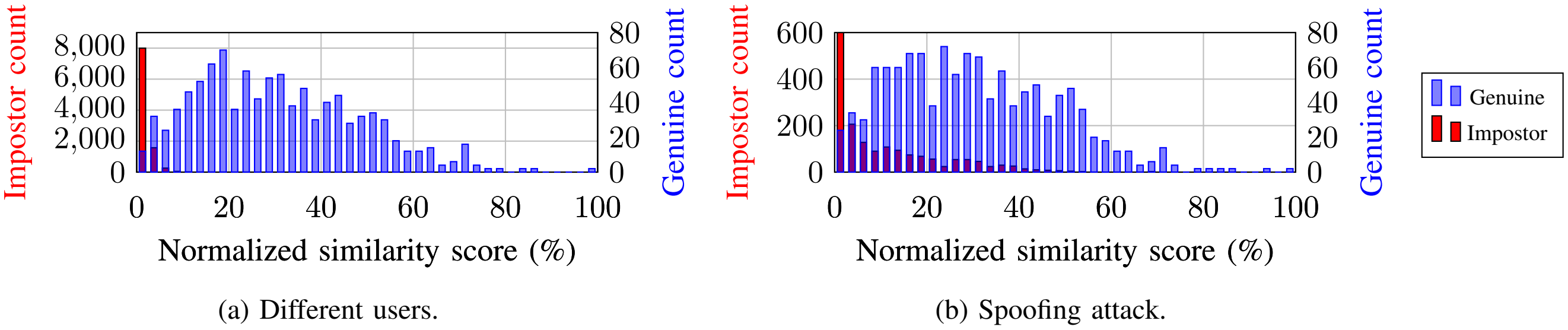
\begin{figure*}[t]
\centering

\begin{subfigure}[b]{0.42\textwidth}
\centering
\begin{tikzpicture}
\begin{axis}[
    ybar,
    legend to name=histogramlegend,
    bar width=2pt,
    width=0.90\linewidth,
    height=0.42\linewidth,
    xlabel={Normalized similarity score (\%)},
    ylabel={Impostor count},
    ylabel style={red},
    grid=major,
    xmin=0, xmax=100,
    ymin=0, ymax=9000,
    enlarge x limits=false,
    enlarge y limits=false,
    tick style={draw=none},
    clip=true
]
\addplot+[ybar, fill=red, draw=black]
table [x=bin, y=impostor] {sourceafis_histogram_data.txt};
\end{axis}

\begin{axis}[
    ybar,
    bar width=2pt,
    legend to name=histogramlegend,
    legend columns=1,
    legend style={draw=black, fill=white, font=\scriptsize},
    width=0.90\linewidth,
    height=0.42\linewidth,
    xlabel={Normalized similarity score (\%)},
    yticklabel pos=right,
    ylabel={Genuine count},
    ylabel style={blue},
    grid=none,
    xmin=0, xmax=100,
    ymin=0, ymax=80,
    enlarge x limits=false,
    enlarge y limits=false,
    tick style={draw=none},
    clip=true
]
\addplot+[ybar, fill=blue, fill opacity=0.5]
table [x=bin, y=genuine] {sourceafis_histogram_data.txt};
\addlegendentry{Genuine}

\addlegendimage{fill=red, mark=none}
\addlegendentry{Impostor}
\end{axis}
\end{tikzpicture}
\caption{Different users.}
\label{fig:histograms_diff_persons}
\end{subfigure}
\hfill
\begin{subfigure}[b]{0.42\textwidth}
\centering
\begin{tikzpicture}
\begin{axis}[
    ybar,
    bar width=2pt,
    width=0.90\linewidth,
    height=0.42\linewidth,
    xlabel={Normalized similarity score (\%)},
    ylabel={Impostor count},
    ylabel style={red},
    grid=major,
    xmin=0, xmax=100,
    ymin=0, ymax=600,
    enlarge x limits=false,
    tick style={draw=none},
    clip=true
]
\addplot+[ybar, fill=red, draw=black]
table[x=score, y=impostor]
{livdet_sourceafis_histogram_best_of_probes_data.txt};
\end{axis}

\begin{axis}[
    ybar,
    bar width=2pt,
    width=0.90\linewidth,
    height=0.42\linewidth,
    xlabel={Normalized similarity score (\%)},
    ylabel={Genuine count},
    ylabel style={blue},
    yticklabel pos=right,
    grid=none,
    xmin=0, xmax=100,
    ymin=0, ymax=80,
    enlarge x limits=false,
    tick style={draw=none},
    clip=true
]
\addplot+[ybar, fill=blue, draw=blue, fill opacity=0.5]
table[x=score, y=genuine]
{livdet_sourceafis_histogram_best_of_probes_data.txt};
\end{axis}
\end{tikzpicture}
\caption{Spoofing attack.}
\label{fig:histogram_spoofing}
\end{subfigure}
\begin{minipage}[b]{0.12\textwidth}
\centering
\raisebox{1.9cm}{\pgfplotslegendfromname{histogramlegend}}
\end{minipage}

\caption{Score histograms for genuine and impostor comparisons under both attack scenarios.}
\label{fig:histograms}
\end{figure*}

In the first scenario, an attacker presents his own fingerprints to the mechanism. 
The impostor scores are all the users' scans evaluated against the reference of the other users in the database.
Figure~\ref{fig:histograms_diff_persons} shows the resulting score histograms.
With an~\EER of~3.8\%, the algorithm’s performance is representative of state-of-the-art fingerprint verification~\cite{Maio2002,Cappelli2006} and the best results achieved in the~\textit{LivDet2015} competition~\cite{LivDet2015}.
In the second scenario, an attacker creates fake fingerprint samples using spoofing materials such as Gelatine, Woodglue, Latex and Ecoflex. We match each spoof sample against the spoofed user's reference images to obtain the impostor score distribution. The spoof samples produce scores that closely resemble the genuine ones, increasing the overlap between the distributions, as Figure~\ref{fig:histogram_spoofing} shows.

\begin{figure*}[t]
\centering
\pgfplotsset{
    impostor curve/.style={line width=0.6pt, dashed},
    genuine curve/.style={line width=0.6pt, solid},
    uniform model/.style={purple},
    quadratic model/.style={orange},
    normal model/.style={cyan},
    ksaxis/.style={
        scale only axis,
        width=0.90\linewidth,
        height=0.35\linewidth,
        xlabel={Threshold (\%)},
        ylabel={Error Rate},
        xmin=0, xmax=100,
        ymin=0, ymax=1,
        grid=major
    }
}

\begin{subfigure}[b]{0.38\textwidth}
\centering
\begin{tikzpicture}
\begin{axis}[
    ksaxis,
    legend to name=kslegend,
    legend columns=1,
    legend style={draw=black, fill=white, font=\scriptsize}
]
\addplot[only marks, red, mark=*, mark size=0.9pt]
table[x=T, y=FAR] {sourceafis_far_frr_data.txt};
\addlegendentry{Empirical \FAR}

\addplot[only marks, blue, mark=*, mark size=0.9pt]
table[x=T, y=FRR] {sourceafis_far_frr_data.txt};
\addlegendentry{Empirical \FRR}

\addplot[impostor curve, uniform model]
table[x=T, y=FAR_uniform] {sourceafis_far_frr_data.txt};
\addlegendentry{Uniform \FAR}

\addplot[genuine curve, uniform model]
table[x=T, y=FRR_uniform] {sourceafis_far_frr_data.txt};
\addlegendentry{Uniform \FRR}

\addplot[impostor curve, quadratic model]
table[x=T, y=FAR_quadratic] {sourceafis_far_frr_data.txt};
\addlegendentry{Quadratic \FAR}

\addplot[genuine curve, quadratic model]
table[x=T, y=FRR_quadratic] {sourceafis_far_frr_data.txt};
\addlegendentry{Quadratic \FRR}
\end{axis}
\end{tikzpicture}
\caption{Different users.}
\label{fig:ks_different_users}
\end{subfigure}
\hfill
\begin{subfigure}[b]{0.38\textwidth}
\centering
\begin{tikzpicture}
\begin{axis}[ksaxis]
\addplot[only marks, red, mark=*, mark size=0.9pt]
table[x=T, y=FAR] {livdet_sourceafis_far_frr_best_of_probes_data.txt};

\addplot[only marks, blue, mark=*, mark size=0.9pt]
table[x=T, y=FRR] {livdet_sourceafis_far_frr_best_of_probes_data.txt};

\addplot[impostor curve, uniform model]
table[x=T, y=FAR_uniform] {livdet_sourceafis_far_frr_best_of_probes_data.txt};

\addplot[genuine curve, uniform model]
table[x=T, y=FRR_uniform] {livdet_sourceafis_far_frr_best_of_probes_data.txt};

\addplot[impostor curve, quadratic model]
table[x=T, y=FAR_quadratic] {livdet_sourceafis_far_frr_best_of_probes_data.txt};

\addplot[genuine curve, quadratic model]
table[x=T, y=FRR_quadratic] {livdet_sourceafis_far_frr_best_of_probes_data.txt};
\end{axis}
\end{tikzpicture}
\caption{Spoofing attack.}
\label{fig:ks_spoofing}
\end{subfigure}
\hfill
\begin{minipage}[b]{0.19\textwidth}
\centering
\raisebox{1.65cm}{\pgfplotslegendfromname{kslegend}}
\end{minipage}

\caption{Empirical~\FAR and~\FRR compared with the uniform and quadratic KS fits, under both attack scenarios.}
\label{fig:approximations}
\end{figure*}
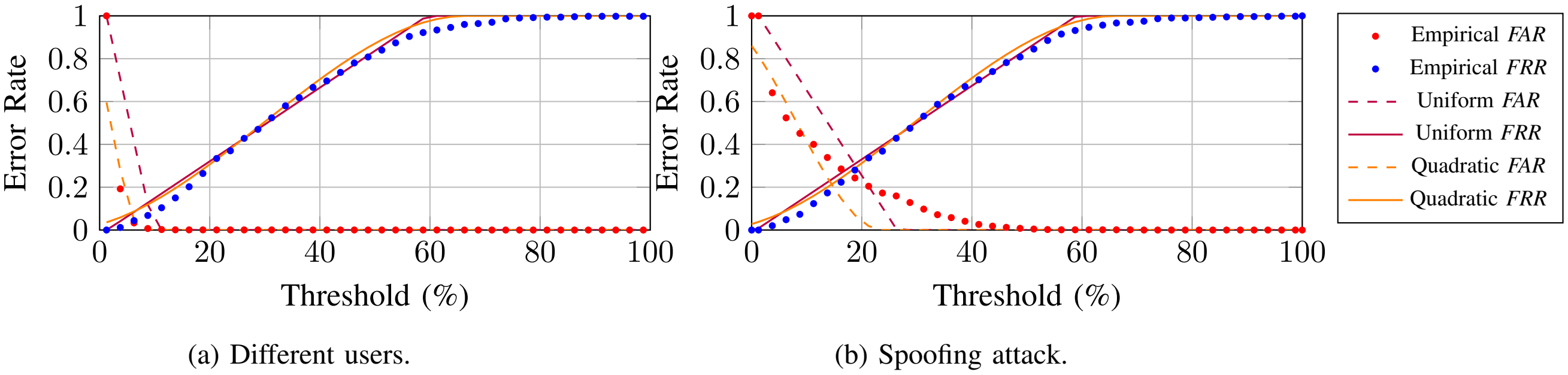

To analyze different mechanisms, we approximate the empirical score distributions. 
We evaluate the accuracy by fitting uniform and quadratic distributions to the genuine and impostor score histograms in both attack scenarios.
For each fitted distribution, we calculate the Kolmogorov-Smirnov~(KS) statistic~\cite{Massey1951} against the~\FRR and~\FAR curves.
Figure~\ref{fig:approximations} presents the resulting~\FAR and~\FRR curves alongside the empirical values for both scenarios.
For the genuine scores, the KS statistic is~$0.04$ for the quadratic distribution and~$0.07$ for the uniform distribution. For the impostor scores it is~$0.17$ for both. These values empirically support using these distributions as approximations of the measured scores.

\section{Single Biometric Credential}\label{sec:mechanisms}
\noindent
We optimize mechanisms with a single biometric credential.
We start with a closed-form approximation~$(\S\ref{sec:quadratic_biocred})$ and then evaluate the mechanism on the biometric dataset~$(\S\ref{sec:eval_single_cred})$.
\subsection{Quadratic Distributed Credential}\label{sec:quadratic_biocred}
\noindent
Our goal is to obtain closed-form expressions that capture the qualitative behaviour of distributions observed in real measurement data. To this end, we analyze a quadratic probability distribution function, which provides a second order approximation of the biometric credential that can also be seen in real fingerprint measurement data~$(\S\ref{sec:real_data})$. This choice is also consistent with the findings of Slobodan et al.~\cite{Slob2005}. Accordingly, we define two probability density functions (PDFs). Let~$f_U$ denote the user distribution with roots~$\alpha_{1}, \alpha_{2}$ and let~$f_A$ denote the attacker distribution with roots~$\beta_{1}, \beta_{2}$. Denote by $a, b, c$ and $d, e, f$ the quadratic coefficients of the user and attacker distributions, respectively, hence:
\[
f_U(s) = 
\left\{
\begin{array}{ll}
    a \cdot s^2+b \cdot s+c & \alpha_1 \leq s \leq \alpha_2 \\
    0 & s > \alpha_2 \lor s < \alpha_1
    \end{array}
\right.
\]
\[
f_A(s) =
\left\{
\begin{array}{ll}
    d \cdot s^2+e \cdot s+f & \beta_1 \leq s \leq \beta_2 \\
    0 & s > \beta_2 \lor s < \beta_1
    \end{array}
\right.
\]
We express the coefficients in terms of the roots and set the integral of each PDF over its roots interval to~1. The derivation of the coefficients is in the Appendix~\ref{app:quad_opt_thr}. 
Therefore, we can write the quadratic PDFs as
\begin{flalign*}
&f_U(s) =
\left\{
\begin{array}{@{}l@{\qquad}l@{}}
     \dfrac{6(s-\alpha_1)(s-\alpha_2)}{(\alpha_1-\alpha_2)^3} & \alpha_1 \leq s \leq \alpha_2 \\
     0, & \text{otherwise}
\end{array}
\right.
&&
\end{flalign*}
\begin{flalign*}
&f_A(s) =
\left\{
\begin{array}{@{}l@{\qquad}l@{}}
     \dfrac{6(s-\beta_1)(s-\beta_2)}{(\beta_1-\beta_2)^3} & \beta_1 \leq s \leq \beta_2 \\
     0, & \text{otherwise}
\end{array}
\right.
&&
\end{flalign*}
These distributions define the error metrics~\FAR and~\FRR as functions of the match threshold~$t$. Denote
\begin{multline*}
\FAR(t)=\\
\begin{cases}
1, & t \le \beta_1,\\[8pt]
\dfrac{\begin{aligned}&2(\beta_2^3-t^3)-3(\beta_1+\beta_2)(\beta_2^2-t^2)\\&\quad+6\beta_1\beta_2(\beta_2-t)\end{aligned}}{(\beta_1-\beta_2)^3}, & \beta_1 < t \le \beta_2,\\[16pt]
0, & t > \beta_2,
\end{cases}
\end{multline*}
\begin{multline*}
\FRR(t)=\\
\begin{cases}
0, & t \le \alpha_1,\\[8pt]
\dfrac{\begin{aligned}&2(t^3-\alpha_1^3)-3(\alpha_1+\alpha_2)(t^2-\alpha_1^2)\\&\quad+6\alpha_1\alpha_2(t-\alpha_1)\end{aligned}}{(\alpha_1-\alpha_2)^3}, & \alpha_1 < t \le \alpha_2,\\[16pt]
1, & t > \alpha_2.
\end{cases}
\end{multline*}

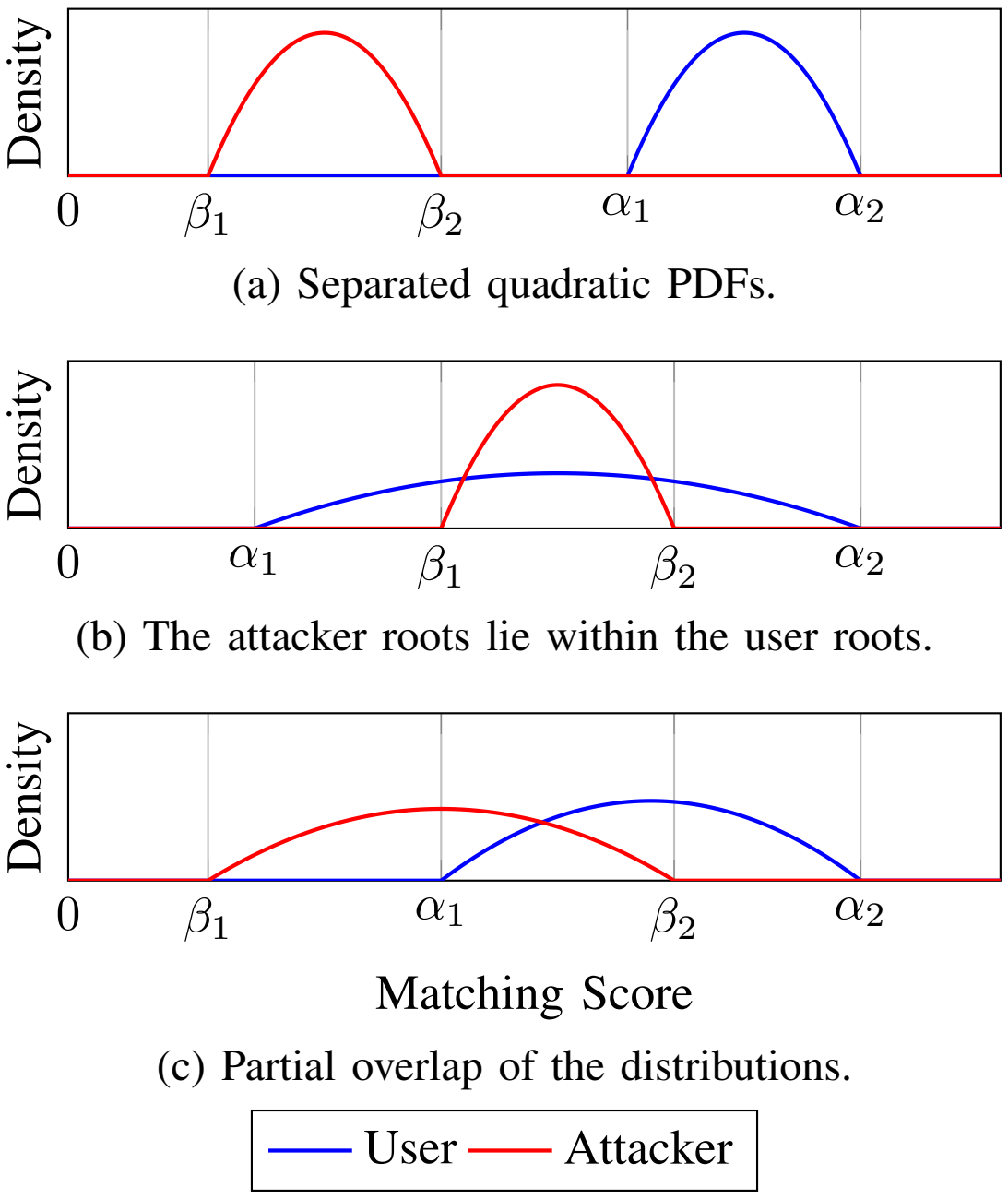
\begin{figure}[t]
\centering

\pgfplotsset{
    quadraticcase/.style={
        scale only axis,
        width=0.78\columnwidth,
        height=0.14\columnwidth,
        xmin=0, xmax=1,
        ymin=0, ymax=7,
        grid=major,
        ytick=\empty,
        ylabel={Density}
    }
}

\begin{subfigure}{\columnwidth}
\centering
\begin{tikzpicture}
\begin{axis}[
    quadraticcase,
    xtick={0,0.15,0.40,0.60,0.85},
    xticklabels={$0$,$\beta_1$,$\beta_2$,$\alpha_1$,$\alpha_2$},
    legend to name=quadraticthreecaseslegend,
    legend columns=2,
    legend style={draw=black, fill=white}
]
\addplot[blue, thick, mark=none]
table [x=s, y=PU_case1] {quadratic_three_cases.txt};
\addlegendentry{User}
\addplot[red, thick, mark=none]
table [x=s, y=PA_case1] {quadratic_three_cases.txt};
\addlegendentry{Attacker}
\end{axis}
\end{tikzpicture}
\vspace{-0.4em}
\caption{Separated quadratic PDFs.}
\label{fig:quadratic_case1_pdf}
\end{subfigure}

\vspace{0.8em}

\begin{subfigure}{\columnwidth}
\centering
\begin{tikzpicture}
\begin{axis}[
    quadraticcase,
    xtick={0,0.20,0.40,0.65,0.85},
    xticklabels={$0$,$\alpha_1$,$\beta_1$,$\beta_2$,$\alpha_2$}
]
\addplot[blue, thick, mark=none]
table [x=s, y=PU_case2] {quadratic_three_cases.txt};
\addplot[red, thick, mark=none]
table [x=s, y=PA_case2] {quadratic_three_cases.txt};
\end{axis}
\end{tikzpicture}
\vspace{-0.4em}
\caption{The attacker roots lie within the user roots.}
\label{fig:quadratic_case2_pdf}
\end{subfigure}

\vspace{0.8em}

\begin{subfigure}{\columnwidth}
\centering
\begin{tikzpicture}
\begin{axis}[
    quadraticcase,
    xlabel={Matching Score},
    xtick={0,0.15,0.40,0.65,0.85},
    xticklabels={$0$,$\beta_1$,$\alpha_1$,$\beta_2$,$\alpha_2$}
]
\addplot[blue, thick, mark=none]
table [x=s, y=PU_case3] {quadratic_three_cases.txt};
\addplot[red, thick, mark=none]
table [x=s, y=PA_case3] {quadratic_three_cases.txt};
\end{axis}
\end{tikzpicture}
\vspace{-0.4em}
\caption{Partial overlap of the distributions.}
\label{fig:quadratic_case3_pdf}
\end{subfigure}

\smallskip
\ref*{quadraticthreecaseslegend}

\caption{Three distinct cases of quadratic attacker and user score distributions.}
\label{fig:quadratic_three_cases}
\end{figure}

Genuine users are expected to produce higher matching scores than attackers, thus we analyze three different cases:

(1)~$\beta_{2} < \alpha_{1}$~(Figure~\ref{fig:quadratic_case1_pdf}): The two distributions are separated. Any threshold $t$ chosen within the range~$\beta_{2} \le t \le \alpha_{1}$ yields zero~\FAR and~\FRR, and therefore achieves a mechanism success probability of~$1$.

(2)~$\alpha_{1} < \beta_{1} < \beta_{2} < \alpha_{2}$~(Figure~\ref{fig:quadratic_case2_pdf}): The attacker distribution bounds lie within the range of the user distribution bounds. The mechanism’s probability of success reduces to the safe probability of the biometric credential, which is given by Equation~\ref{eqn:safe_prob}.
The~\FAR is one for any~$t \le \beta_1$ and zero for any~$t \ge \beta_2$. Thus
\begin{multline*}
P_{\mathrm{success}}(t)=\\
\begin{cases}
0,
& t<\beta_1,\\[8pt]
-\dfrac{\begin{aligned}&(t-\alpha_2)^2(t-\beta_1)^2\\&\quad\cdot(2t-3\alpha_1+\alpha_2)(2t+\beta_1-3\beta_2)\end{aligned}}{(\alpha_1-\alpha_2)^3(\beta_1-\beta_2)^3},
& \beta_1 \le t \le \beta_2,\\[16pt]
-\dfrac{(t-\alpha_2)^2(2t-3\alpha_1+\alpha_2)}
{(\alpha_1-\alpha_2)^3},
& \beta_2 \le t \le \alpha_2,\\[8pt]
0,
& t>\alpha_2.
\end{cases}
\end{multline*}

(3)~$\beta_{1} < \alpha_{1} < \beta_{2} < \alpha_{2}$~(Figure~\ref{fig:quadratic_case3_pdf}): The user and attacker distributions partially overlap. We maintain the same approach as in case~(2) to calculate the probability of success. The~\FAR is one for any~$t \le \beta_1$ and zero for any~$t \ge \beta_2$, and the~\FRR is zero for any~$t \le \alpha_1$ and one for any~$t \ge \alpha_2$. Thus, in this case, we obtain five regions of the success probability function
\begin{multline*}
P_{\mathrm{success}}(t)=\\
\begin{cases}
0,
& t<\beta_1,\\[8pt]
\dfrac{(t-\beta_1)^2(2t+\beta_1-3\beta_2)}
{(\beta_1-\beta_2)^3},
& \beta_1 \le t \le \alpha_1,\\[12pt]
-\dfrac{\begin{aligned}&(t-\alpha_2)^2(t-\beta_1)^2\\&\quad\cdot(2t-3\alpha_1+\alpha_2)(2t+\beta_1-3\beta_2)\end{aligned}}{(\alpha_1-\alpha_2)^3(\beta_1-\beta_2)^3},
& \alpha_1 \le t \le \beta_2,\\[16pt]
-\dfrac{(t-\alpha_2)^2(2t-3\alpha_1+\alpha_2)}
{(\alpha_1-\alpha_2)^3},
& \beta_2 \le t \le \alpha_2,\\[8pt]
0,
& t>\alpha_2.
\end{cases}
\end{multline*}
The second and third intervals in case~(2) are identical to the third and fourth intervals in case~(3) and therefore, we analyze them together. 
We differentiate~$P_{\text{success}}(t)$ in every interval. In the second and fourth intervals the only critical points lie at~$t=\beta_1$ and~$t=\alpha_2$, where the derivative does not change sign in the required direction, and therefore these intervals contain no maximum. We turn to the third interval, where the derivative is a cubic polynomial multiplied by two linear factors that vanish outside the interval. Thus, the critical points depend solely on the cubic term, which reveals exactly one real root. The full analysis is in Appendix~\ref{app:quad_opt_thr}.

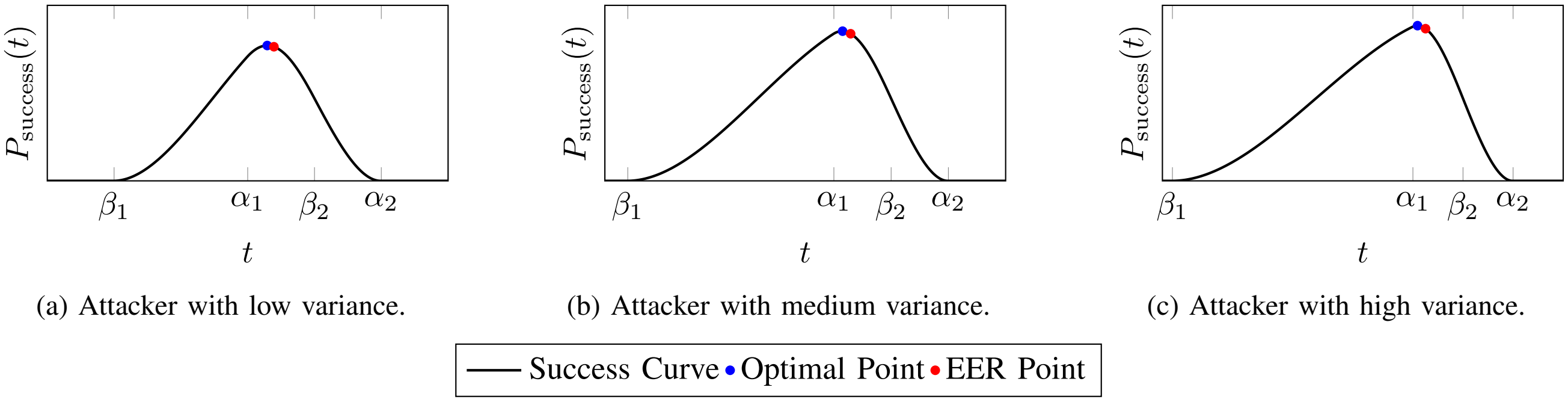
\begin{figure*}[t]
\centering

\begin{subfigure}[t]{0.31\textwidth}
\centering
\begin{tikzpicture}
\begin{axis}[
    scale only axis,
    width=0.8\linewidth,
    height=0.35\linewidth,
    xlabel={$t$},
    ylabel={$P_{\mathrm{success}}(t)$},
    xmin=1.5, xmax=4.5,
    ymin=0, ymax=1.05,
    xticklabels={$\beta_1$,$\alpha_1$,$\beta_2$,$\alpha_2$},
    xtick={2,3,3.5,4},
    ytick=\empty,
    legend to name=successlegend,
    legend columns=3,
    legend style={draw=black, fill=white}
]
\addplot[black, thick, mark=none]
table [x=s, y=Ps] {parabola_case_a.txt};
\addlegendentry{Success Curve}

\addplot[only marks, mark=*, mark size=1.3pt, blue]
table [x=T_opt, y=Ps_opt] {parabola_case_a_points.txt};
\addlegendentry{Optimal Point}

\addplot[only marks, mark=*, mark size=1.3pt, red]
table [x=T_eer, y=Ps_eer] {parabola_case_a_points.txt};
\addlegendentry{EER Point}
\end{axis}
\end{tikzpicture}
\caption{Attacker with low variance.}
\end{subfigure}
\hfill
\begin{subfigure}[t]{0.31\textwidth}
\centering
\begin{tikzpicture}
\begin{axis}[
    scale only axis,
    width=0.8\linewidth,
    height=0.35\linewidth,
    xlabel={$t$},
    ylabel={$P_{\mathrm{success}}(t)$},
    xticklabels={$\beta_1$,$\alpha_1$,$\beta_2$,$\alpha_2$},
    xtick={1.2,3,3.5,4},
    xmin=1, xmax=4.5,
    ymin=0, ymax=1.05,
    ytick=\empty
]
\addplot[black, thick, mark=none]
table [x=s, y=Ps] {parabola_case_b.txt};

\addplot[only marks, mark=*, mark size=1.3pt, blue]
table [x=T_opt, y=Ps_opt] {parabola_case_b_points.txt};

\addplot[only marks, mark=*, mark size=1.3pt, red]
table [x=T_eer, y=Ps_eer] {parabola_case_b_points.txt};
\end{axis}
\end{tikzpicture}
\caption{Attacker with medium variance.}
\end{subfigure}
\hfill
\begin{subfigure}[t]{0.31\textwidth}
\centering
\begin{tikzpicture}
\begin{axis}[
    scale only axis,
    width=0.8\linewidth,
    height=0.35\linewidth,
    xlabel={$t$},
    ylabel={$P_{\mathrm{success}}(t)$},
    xticklabels={$\beta_1$,$\alpha_1$,$\beta_2$,$\alpha_2$},
    xtick={0.6,3,3.5,4},
    xmin=0.5, xmax=4.5,
    ymin=0, ymax=1.05,
    ytick=\empty
]
\addplot[black, thick, mark=none]
table [x=s, y=Ps] {parabola_case_c.txt};

\addplot[only marks, mark=*, mark size=1.3pt, blue]
table [x=T_opt, y=Ps_opt] {parabola_case_c_points.txt};

\addplot[only marks, mark=*, mark size=1.3pt, red]
table [x=T_eer, y=Ps_eer] {parabola_case_c_points.txt};
\end{axis}
\end{tikzpicture}
\caption{Attacker with high variance.}
\end{subfigure}

\medskip

\pgfplotslegendfromname{successlegend}
\caption{Success probability for three quadratic attacker distributions.}
\label{fig:success_per_attacker_1_quadratic_cred}
\end{figure*}

To demonstrate that this optimal threshold differs from the Equal Error Rate (\EER) threshold, we compute the~\EER threshold as follows:
\begin{equation*}
t_{\EER} = \frac{\alpha_1 \beta_1 - \alpha_2 \beta_2}{\alpha_1 - \alpha_2 + \beta_1 - \beta_2}.
\end{equation*}
We observe that the two thresholds differ.
The optimal threshold~$t_{\text{opt}}$ moves farther from the~\EER threshold~$t_{\EER}$ as the variance of the attacker distribution increases and the more asymmetric the user and attacker distributions become. 

Moreover, increasing the variance of an attacker distribution shifts the optimal threshold~$t_{\text{opt}}$ towards~$\alpha_1$, reducing the~\FRR to zero. In contrast, the~\EER threshold remains fixed balancing between the~\FAR and~\FRR. This shift indicates that when increasing the variance, the optimal threshold prioritizes minimizing the false rejection rate, rather than balancing both error rates, as shown in Figure~\ref{fig:success_per_attacker_1_quadratic_cred}.

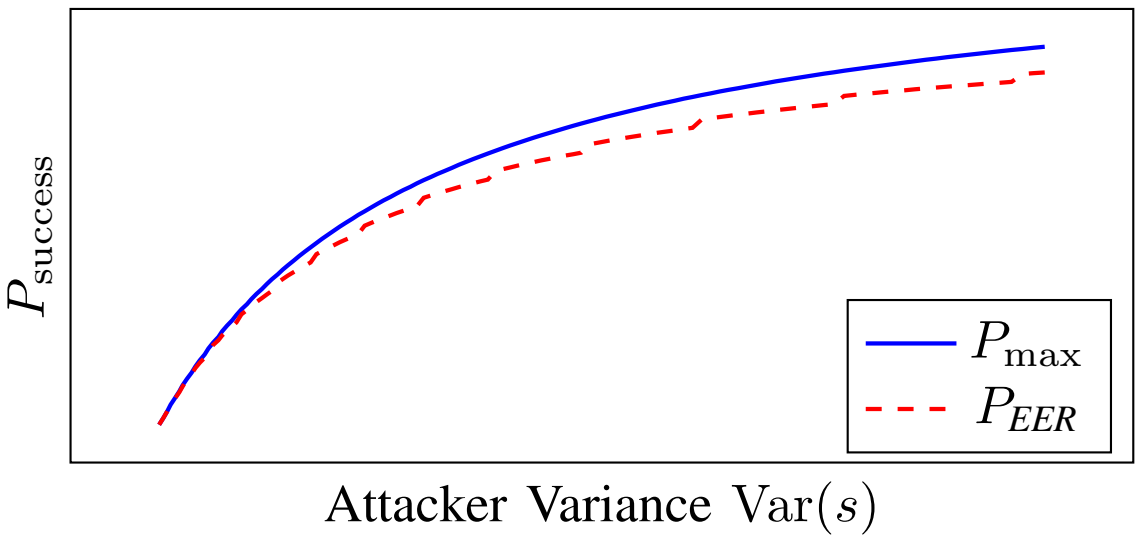
\begin{figure}[t]
\centering
\begin{tikzpicture}
\begin{axis}[
    scale only axis,
    width=0.82\columnwidth,
    height=0.35\columnwidth,
    xlabel={Attacker Variance $\mathrm{Var}(s)$},
    ylabel={$P_{\mathrm{success}}$},
    xtick=\empty,
    ytick=\empty,
    grid=none,
    legend style={
        at={(0.98,0.02)},
        anchor=south east,
        draw=black,
        fill=white
    }
]
\addplot[thick, blue, mark=none]
table [x=variance, y=Pmax] {gap_vs_variance_parabola.txt};
\addlegendentry{$P_{\max}$}

\addplot[thick, red, dashed, mark=none]
table [x=variance, y=PEER] {gap_vs_variance_parabola.txt};
\addlegendentry{$P_{\EER}$}
\end{axis}
\end{tikzpicture}

\caption{Comparison between the optimal threshold and the \EER threshold as a function of the attacker's variance.}
\label{fig:gap_vs_variance_parabola_success}
\end{figure}

To quantify the effect of the variance on the deviation between the optimal threshold~$t_{\text{opt}}$ and~\EER threshold~$t_{\EER}$, we numerically compute this gap as a function of the attacker's variance. Higher attacker variance enlarges the gap between the two success probabilities, as shown in Figure~\ref{fig:gap_vs_variance_parabola_success}. Operating at~$t_{\text{opt}}$ rather than the~\EER threshold is therefore most valuable when the attacker distribution spans a wide interval.

\subsection{Empirical Evaluation}\label{sec:eval_single_cred}
\noindent
We compare the~\EER threshold and the optimal threshold in a mechanism that uses only a biometric credential, using the~\FAR and~\FRR obtained in~$(\S\ref{sec:real_data})$~(Figure~\ref{fig:approximations}). From these error rates we calculate the biometric credential’s fault probabilities~(Equation~\ref{eqn:safe_prob}), and the mechanism’s success probability, which in this case is simply~$P_{safe}$.

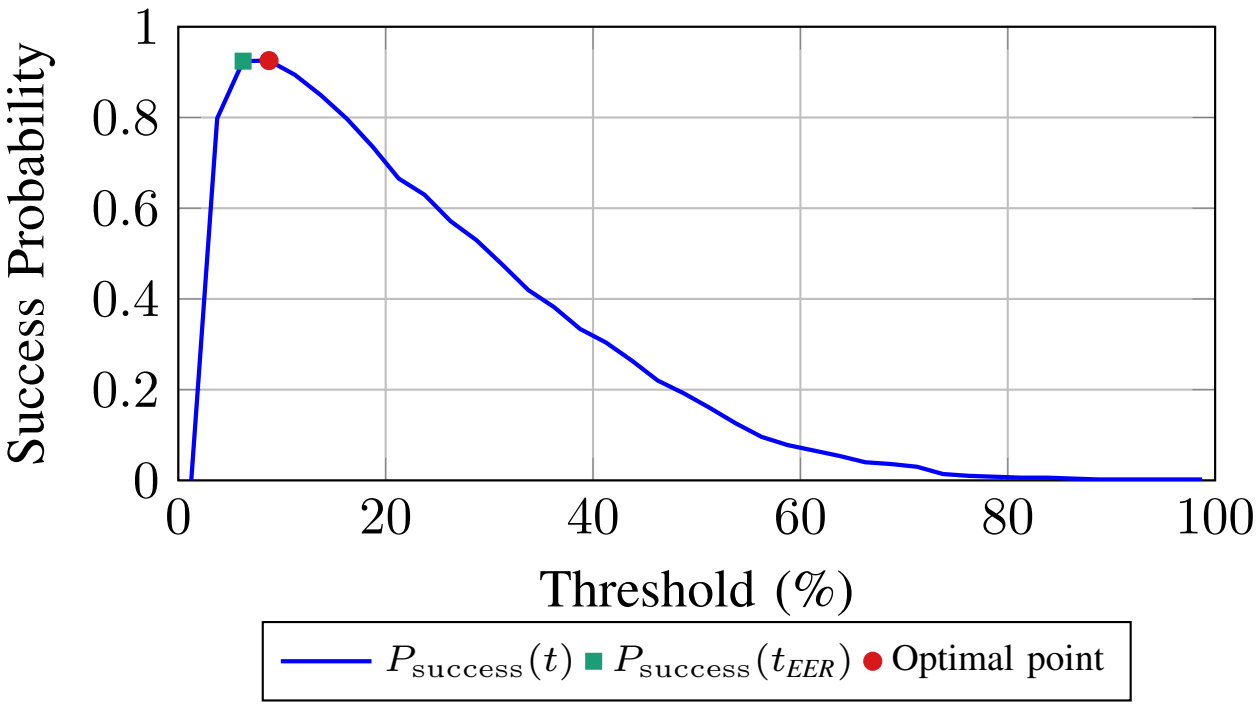
\begin{figure}[t]
\centering
\begin{tikzpicture}
\begin{axis}[
    scale only axis,
    width=0.8\columnwidth,
    height=0.35\columnwidth,
    xlabel={Threshold (\%)},
    ylabel={Success Probability},
    xmin=0, xmax=100,
    ymin=0, ymax=1,
    grid=major,
    legend style={
        at={(0.5,-0.31)},
        anchor=north,
        legend columns=3,
        draw=black,
        fill=white,
        font=\scriptsize
    },
    filter discard warning=false
]

\addplot[thick, blue, mark=none]
table [x=T, y=P_success] {sourceafis_p_success_data.txt};
\addlegendentry{$P_{\mathrm{success}}(t)$}

\addplot[only marks, mark=square*, mark size=1.4pt, myGreen]
table [x=T_eer, y=P_eer] {sourceafis_p_success_points.txt};
\addlegendentry{$P_{\mathrm{success}}(t_{\EER})$}

\addplot[only marks, mark=*, mark size=1.6pt, myRed]
table [x=T_opt, y=P_opt] {sourceafis_p_success_points.txt};
\addlegendentry{Optimal point}

\end{axis}
\end{tikzpicture}
\caption{Success probability with a biometric credential, different-person attack.}
\label{fig:bio_only_sourceafis_reg_scoring}
\end{figure}

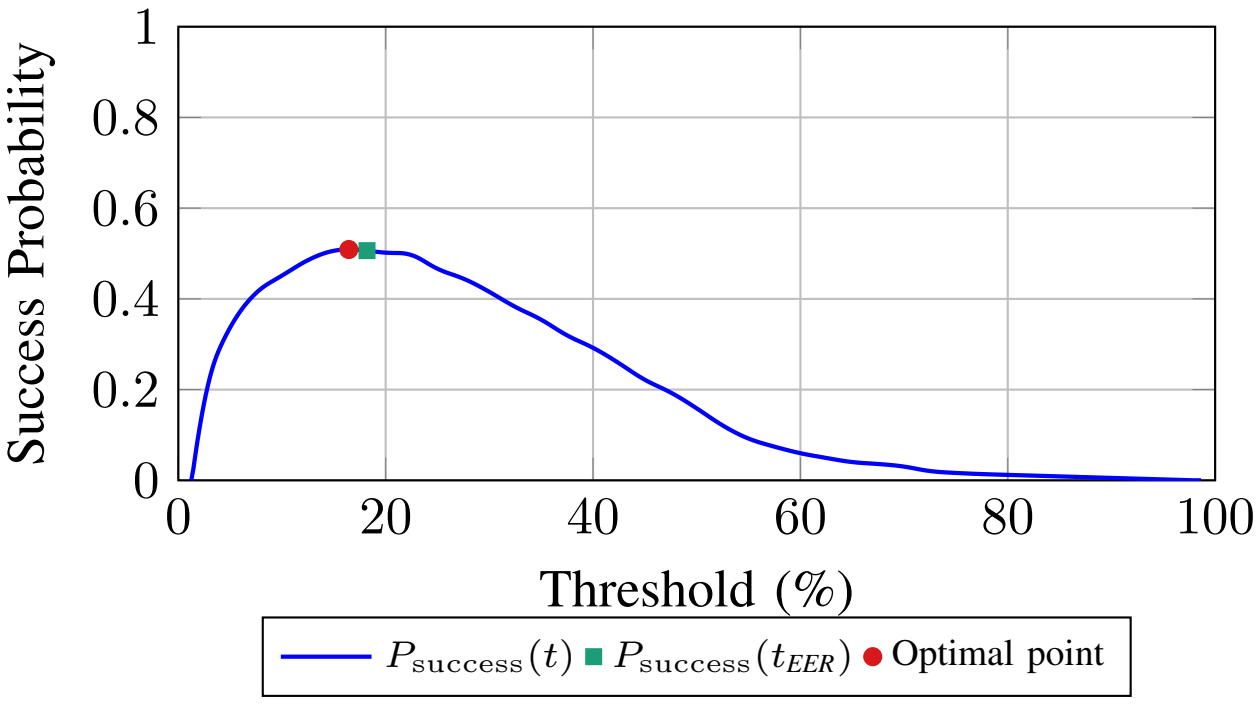
\begin{figure}[t]
\centering
\begin{tikzpicture}
\begin{axis}[
    scale only axis,
    width=0.8\columnwidth,
    height=0.35\columnwidth,
    xlabel={Threshold (\%)},
    ylabel={Success Probability},
    xmin=0, xmax=100,
    ymin=0, ymax=1,
    grid=major,
    legend style={
        at={(0.5,-0.30)},
        anchor=north,
        legend columns=3,
        draw=black,
        fill=white,
        font=\scriptsize
    },
    each nth point=2,
    filter discard warning=false
]

\addplot[thick, blue, mark=none]
table [x=T, y=P_success] {livdet_sourceafis_p_success_best_of_probes_data.txt};
\addlegendentry{$P_{\mathrm{success}}(t)$}

\addplot[only marks, mark=square*, mark size=1.4pt, myGreen]
table [x=T_eer, y=P_eer] {livdet_sourceafis_p_success_best_of_probes_points.txt};
\addlegendentry{$P_{\mathrm{success}}(t_{\EER})$}

\addplot[only marks, mark=*, mark size=1.6pt, myRed]
table [x=T_opt, y=P_opt] {livdet_sourceafis_p_success_best_of_probes_points.txt};
\addlegendentry{Optimal point}

\end{axis}
\end{tikzpicture}
\caption{Success probability with a biometric credential, spoofing attack.}
\label{fig:livdet_sourceafis_success}
\end{figure}

Under the different-person attack, where an attacker uses his own fingerprints, the optimal threshold differs from the~\EER point and achieves a higher success probability~(Figure~\ref{fig:bio_only_sourceafis_reg_scoring}). However, the improvement is small: the success probability increases from~92.42\% to~92.54\%. We move to analyze the spoofing attack, where the~\EER rises significantly from~3.8\% to~24.8\%. Despite the increased overlap between the user and attacker distributions, the improvement from optimizing the threshold remains small~(Figure~\ref{fig:livdet_sourceafis_success}): the success probability increases from~50.64\% to~50.88\%. 

Across both attack scenarios, optimizing the threshold marginally improves the success probability. This explains why the~\EER heuristic has been sufficient in practice for a mechanism that uses a single biometric credential and a single attempt.

\section{Two Credentials}\label{sec:two_cred}
\noindent
We explore mechanisms that combine a biometric credential and an atomic credential. We symbolically analyze such mechanisms~$(\S\ref{sec:atm_biocred})$ and evaluate them on public datasets~$(\S\ref{sec:two_credentials_empirical_eval})$. We then characterize when such mechanisms achieve greater success than a mechanism using an atomic credential alone. We show they never do when the atomic credential can only be safe or stolen~$(\S\ref{sec:no_success_improvement})$. Finally, we present a necessary and sufficient condition for improvement~$(\S\ref{sec:necessary_sufficient_success_condition})$ and extend it to multiple atomic credentials.

\subsection{One Atomic and One Biometric Credential}\label{sec:atm_biocred}
\noindent
For a mechanism~$M$ combining two independently and identically distributed credentials, we defined mechanism's success under two scenarios:
a. \emph{AND}: The user can access both credentials, while the attacker cannot access at least one of the credentials. The mechanism succeeds when both credentials are in the safe state or when one is in the safe state and the other is in the leak state. Conversely, if either credential is in the lost or stolen state, the user cannot satisfy the mechanism, and the mechanism fails.
\begin{equation}
    \label{eqn:andsuccess}
P_{\text{Success}}(M^{\text{AND}}) = P^1_{safe} \cdot P^2_{safe} + P^1_{safe} \cdot P^2_{leak} + P^2_{safe} \cdot P^1_{leak}
\end{equation}
\noindent
b. \emph{OR}: The user can access at least one credential, while the attacker cannot access either of them. The mechanism succeeds when both credentials are in the safe state or when one is in the safe state and the other is in the lost state. If either credential is leaked or stolen, an attacker can satisfy the mechanism and thus the mechanism fails.
\begin{equation}
    \label{eqn:orsuccess}
P_{\text{Success}}(M^{\text{OR}}) = P^1_{safe} \cdot P^2_{safe} + P^1_{safe} \cdot P^2_{loss} + P^2_{safe} \cdot P^1_{loss}
\end{equation}

We start by analyzing the case of an \emph{AND} mechanism that combines an atomic credential and a biometric credential. 
We define the atomic credential with a constant value of each of its state probabilities as~$P^1_{safe}$, $P^1_{loss}$, $P^1_{leak}$, $P^1_{stolen}$ corresponding respectively to each one of the states:~${\text{safe}}$,~${\text{loss}}$,~${\text{leak}}$ and~${\text{stolen}}$. 
We define the biometric credential by its PDFs for the user and the attacker,~$f_U$ and~$f_A$ respectively, and its state probabilities by the error metrics~\FAR and~\FRR as described in Equation~\ref{eqn:safe_prob}. We consider uniform distribution as a first-order approximation of a biometric credential's distribution. Denote by~$u_1, u_2$ the user's PDF bounds and by~$a_1, a_2$ the attacker's PDF bounds, as shown in Figure~\ref{fig:uniform_three_cases}. Moreover, we consider the overlapping case between the user and attacker distributions, as this represents the common case among real-world scenarios. Thus, we assume that~$a_1 < u_1 < a_2 < u_2$.
We plug the state probabilities of an atomic and a biometric credential into Equation~\ref{eqn:andsuccess}. Thus, the probability of success is a function of the threshold $t$ and divided into 5 intervals. Denote:
\begin{multline*}
P_{\mathrm{success}}(t)=\\
\begin{cases}
P^1_{safe}, 
& t \le a_1 \\
P^1_{safe} + P^1_{leak}\left(1-\dfrac{a_2 - t}{a_2 - a_1}\right), 
& a_1 < t \le u_1 \\
\dfrac{u_2 - t}{u_2 - u_1}\left[P^1_{safe} + P^1_{leak}\left(\dfrac{t - a_1}{a_2 - a_1}\right)\right],
& u_1 < t \le a_2 \\
\dfrac{u_2 - t}{u_2 - u_1}\cdot(P^1_{safe} + P^1_{leak}),
& a_2 < t \le u_2 \\
0, 
& t > u_2 .
\end{cases}
\end{multline*}

The success probability is constant in the first interval, strictly increasing in the second, quadratic in the third, strictly decreasing in the fourth, and zero in the fifth.
The global optimum therefore lies in the third interval, $u_1 < t \le a_2$, where the user and attacker distributions overlap and the success function attains an interior maximum. Denote the critical point
\begin{equation*}
\hat{t}
=
\frac{
u_2 + a_2
- (a_2 - a_1)\,\dfrac{P^1_{safe} + P^1_{leak}}{P^1_{leak}}
}{2}.
\end{equation*}
The optimal threshold is this point clipped to the interval boundaries,
\begin{equation*}
t_{\text{opt}}^{\mathrm{AND}} = \min\left\{a_2,\;\max\left\{u_1,\;\hat{t}\right\}\right\}.
\end{equation*}
Since the optimal threshold is clipped to~$[u_1, a_2]$, the success probability is at least~$P_{\text{success}}(u_1)$, which exceeds~$P^1_{safe}$. Integrating the biometric credential therefore strictly improves the mechanism over using the atomic credential alone.

The optimum's position reveals which credential the mechanism relies on.
As the variance of the attacker distribution increases,~$t_{\text{opt}}^{\mathrm{AND}}$ shifts toward the lower boundary~$u_1$.
An atomic credential with high~$P^1_{safe}$ and low~$P^1_{leak}$ shifts it toward $u_1$ as well, and the mechanism's success then depends mainly on the atomic credential.
Conversely, high~$P^1_{leak}$ and low~$P^1_{safe}$ shift it toward the upper boundary~$a_2$, and the mechanism relies more heavily on the biometric credential.

A similar analysis of the \emph{OR} mechanism shows its global optimum lies in the same third interval:
\begin{equation*}
\hat{t}
=
\frac{a_1 P^1_{loss} + u_2 (P^1_{safe} + P^1_{loss}) - P^1_{safe} u_1}{2 P^1_{loss}}.
\end{equation*}
The optimal threshold is this point clipped to the interval boundaries,
\begin{equation*}
t_{\text{opt}}^{\mathrm{OR}} = \min\left\{a_2,\;\max\left\{u_1,\;\hat{t}\right\}\right\}.
\end{equation*}
For both mechanisms the optimal threshold differs, in general, from the~\EER threshold,~$t_{\EER} = (a_1 u_1 - a_2 u_2)/(a_1 - a_2 + u_1 - u_2)$.

We observe that the optimal threshold of the biometric credential in both mechanisms is not, in general, the same as its optimal threshold when used without the atomic credential.
The full interval analysis and the resulting success probabilities are in the Appendix~\ref{app:two_cred_intervals}.

\subsection{Empirical Evaluation}\label{sec:two_credentials_empirical_eval}
\begin{figure}[t]
\centering
\pgfplotsset{
    andoraxis/.style={
        scale only axis,
        width=0.82\columnwidth,
        height=0.35\columnwidth,
        xlabel={Threshold (\%)},
        ylabel={Success Probability},
        xmin=0, xmax=100,
        ymin=0, ymax=1,
        grid=major,
        filter discard warning=false
    }
}

\begin{subfigure}{\columnwidth}
\centering
\begin{tikzpicture}
\begin{axis}[
    andoraxis,
    legend to name=andorlegend,
    legend columns=3,
    legend style={draw=black, fill=white, font=\scriptsize}
]

\addplot[thick, blue, mark=none]
table [x=T, y=P_and] {sourceafis_success_and_or_data.txt};
\addlegendentry{$P_{\mathrm{success}}^{\mathrm{AND}}(t)$}

\addplot[thick, myOrange, mark=none]
table [x=T, y=P_or] {sourceafis_success_and_or_data.txt};
\addlegendentry{$P_{\mathrm{success}}^{\mathrm{OR}}(t)$}

\addplot[only marks, mark=*, mark size=1.5pt, blue]
table [x=T_and_opt, y=P_and_opt] {sourceafis_success_and_or_points.txt};
\addlegendentry{AND optimum}

\addplot[only marks, mark=x, mark size=1.9pt, myOrange]
table [x=T_or_opt, y=P_or_opt] {sourceafis_success_and_or_points.txt};
\addlegendentry{OR optimum}

\addplot[only marks, mark=square*, mark size=1.4pt, myGreen]
table [x=T_eer, y=P_and_eer] {sourceafis_success_and_or_points.txt};
\addlegendentry{AND at \EER}

\addplot[only marks, mark=diamond*, mark size=1.5pt, myRed]
table [x=T_eer, y=P_or_eer] {sourceafis_success_and_or_points.txt};
\addlegendentry{OR at \EER}

\addplot[thick, black, dashed, domain=0:100] {0.7};
\addlegendentry{Atomic credential only}

\end{axis}
\end{tikzpicture}
\caption{Different-person attack.}
\label{fig:bio_atm_sourceafis_reg_scoring}
\end{subfigure}
\begin{subfigure}{\columnwidth}
\centering
\begin{tikzpicture}
\begin{axis}[
    andoraxis,
    each nth point=2
]

\addplot[thick, blue, mark=none]
table [x=T, y=P_and] {livdet_sourceafis_success_and_or_best_of_probes_data.txt};

\addplot[thick, myOrange, mark=none]
table [x=T, y=P_or] {livdet_sourceafis_success_and_or_best_of_probes_data.txt};

\addplot[only marks, mark=*, mark size=1.5pt, blue]
table [x=T_and_opt, y=P_and_opt] {livdet_sourceafis_success_and_or_best_of_probes_points.txt};

\addplot[only marks, mark=x, mark size=1.9pt, myOrange]
table [x=T_or_opt, y=P_or_opt] {livdet_sourceafis_success_and_or_best_of_probes_points.txt};

\addplot[only marks, mark=square*, mark size=1.4pt, myGreen]
table [x=T_eer, y=P_and_eer] {livdet_sourceafis_success_and_or_best_of_probes_points.txt};

\addplot[only marks, mark=diamond*, mark size=1.5pt, myRed]
table [x=T_eer, y=P_or_eer] {livdet_sourceafis_success_and_or_best_of_probes_points.txt};

\addplot[thick, black, dashed, domain=0:100] {0.7};

\end{axis}
\end{tikzpicture}
\caption{Spoofing attack.}
\label{fig:livdet_and_or_success}
\end{subfigure}

\smallskip
\pgfplotslegendfromname{andorlegend}

\caption{AND and OR mechanisms' success probability.}
\label{fig:and_or_success}
\end{figure}
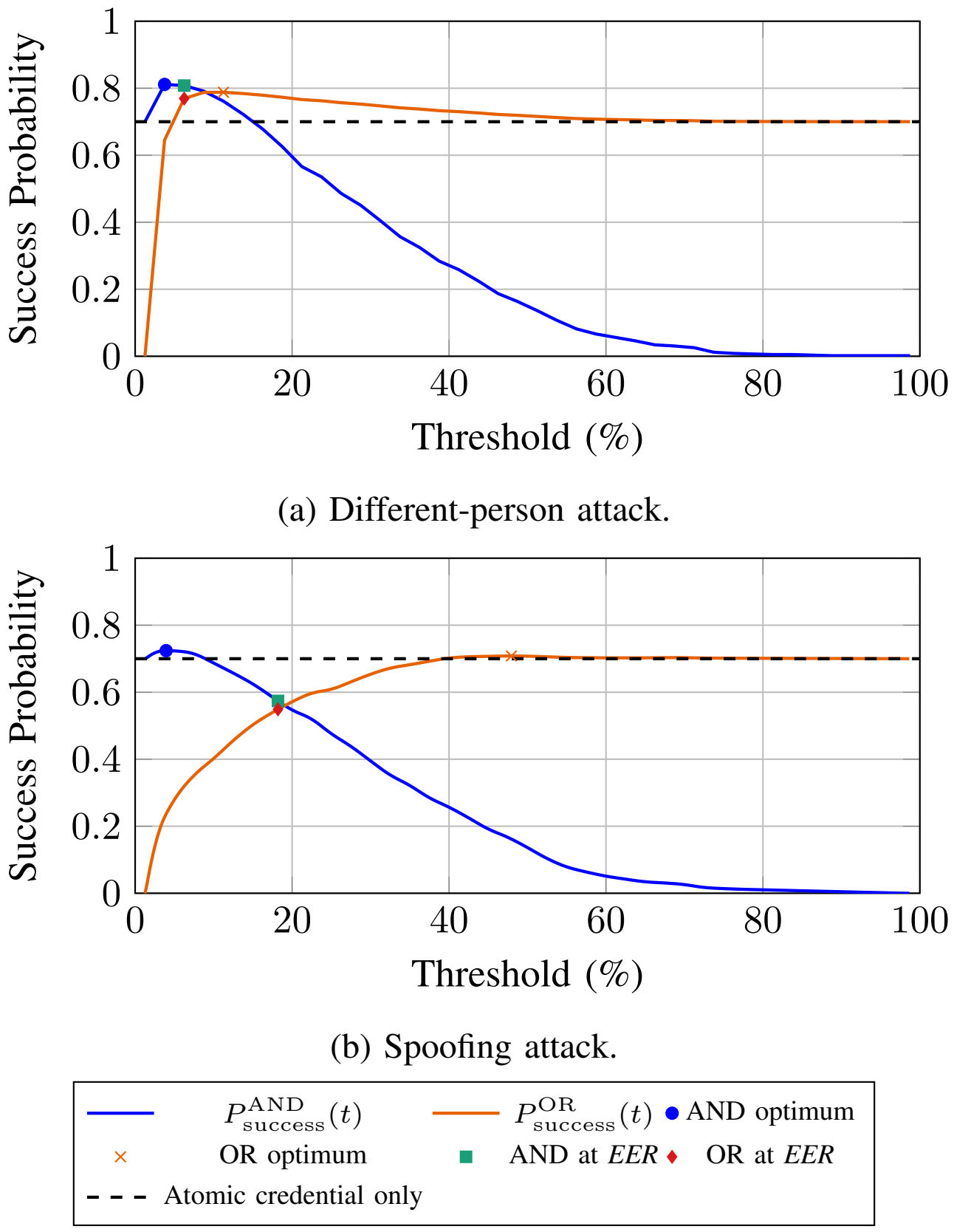

\noindent
We evaluate the mechanisms using the real biometric credential parameters obtained in~$(\S\ref{sec:real_data})$.
We first consider the different-person attack scenario, where attackers present their own fingerprints to the mechanism. The mechanisms combine this biometric credential with an atomic credential. Since no data is available on the fault probabilities of atomic credentials, we set them arbitrarily to~$P^1_{safe} = 0.7$, $P^1_{leak} = 0.15$, $P^1_{loss} = 0.1$, and $P^1_{stolen} = 0.05$. We illustrate  the success probabilities of the \emph{AND mechanism}~(Equation~\ref{eqn:andsuccess}), and the \emph{OR mechanism}~(Equation~\ref{eqn:orsuccess}) as functions of the threshold~$t$ in Figure~\ref{fig:bio_atm_sourceafis_reg_scoring}. The AND and OR mechanisms achieve success probabilities of~$0.80$ and~$0.76$ at the~\EER point, and~$0.81$ and~$0.78$ at their optimal operating points. Both mechanisms operating at their optimal thresholds achieve success probabilities that are~11-16\% higher than that of a mechanism using only the atomic credential, demonstrating the benefit of combining the two credentials.

However optimizing the thresholds provides only a small improvement over the \EER threshold for both mechanisms, since the biometric credential already has a very low \EER, due to the small overlap between the genuine and impostor distributions.

The picture changes when the attacker is spoofing the fingerprints, since the overlap between the genuine and impostor score distributions grows. Figure~\ref{fig:livdet_and_or_success} shows the success probabilities of both mechanisms under this attack. The AND and OR mechanisms achieve~$0.57$ and~$0.54$ at the~\EER point, and~$0.72$ and~$0.71$ at their optima. The optimal threshold reduces the failure probability between~20\%-72\% compared to the~\EER threshold for the two mechanisms. Moreover, a mechanism combining both credentials at the~\EER threshold may achieve a lower success probability than a mechanism using either credential alone. These results demonstrate that using a non-optimal biometric threshold can reduce the success probability when combining credentials in an authentication mechanism. Table~\ref{tab:psafe_sweep_improvement} sweeps the atomic credential's fault probabilities and shows that the more reliable the atomic credential, the greater the improvement from optimizing the threshold, reaching~72\% when~$P^1_{safe} = 0.90$.

\begin{table*}[t]
\centering
\caption{Comparison between the success probabilities, under a spoofing attack, obtained at the EER threshold and the maximal success probabilities. Bold EER values indicate the worse composition, whereas bold maximal values indicate the best composition. The bold safe column indicating the success probability of a mechanism uses an atomic credential only. The improvement column shows the percentage of improvement between the failure probability at the optimal mechanism success and the failure probability at the maximal mechanism success at EER threshold.}
\label{tab:psafe_sweep_improvement}
\begin{tabular}{cccccccccc}
\toprule
$\mathbf{P_{safe}}$ & $P_{loss}$ & $P_{leak}$ & $P_{theft}$ & AND at EER & OR at EER & Max AND & Max OR & Improvement \\
\midrule
\textbf{0.60} & 0.30 & 0.05 & 0.05 & \textbf{0.45} & 0.58 & 0.60 & \textbf{0.66} & 20.25\% \\
\textbf{0.60} & 0.05 & 0.30 & 0.05 & 0.57 & \textbf{0.45} & \textbf{0.68} & 0.60 & 24.94\% \\
\textbf{0.75} & 0.15 & 0.05 & 0.05 & \textbf{0.56} & 0.61 & 0.75 & \textbf{0.77} & 40.39\% \\
\textbf{0.82} & 0.05 & 0.08 & 0.05 & 0.62 & \textbf{0.61} & \textbf{0.824} & 0.82 & 53.20\% \\
\textbf{0.90} & 0.00 & 0.05 & 0.05 & 0.66 & \textbf{0.64} & 0.89 & \textbf{0.905} & 72.19\% \\
\bottomrule
\end{tabular}
\end{table*}

\subsection{No Improvement In Mechanism Success}\label{sec:no_success_improvement}
\noindent
We show that given an atomic credential that is either safe or stolen, there is no benefit in combining it with a biometric credential.
\begin{proposition}\label{thm:no_improvement}
    Let~$c_1$ be an atomic credential with~${P^1_\text{loss} = P^1_\text{leak} = 0}$, $c_2$ be a biometric credential with user distribution~$f_U(t)$ and attacker distribution~$f_A(t)$, and~$M$ be the mechanism using only~$c_1$. Then, for a mechanism~$\bar{M}$ using~$c_1$,~$c_2$ in \emph{AND} or \emph{OR} compositions it holds that
    \begin{equation*}
        P_{\mathrm{success}}^{\bar{M}} \le P_{\mathrm{success}}^{M}.
    \end{equation*}
\end{proposition}
\noindent
Intuitively, a mechanism that uses the atomic credential alone succeeds whenever that credential is safe. 
Adding a biometric credential can only reject the user in some of those cases. 
It never helps when the atomic credential is stolen, since the attacker then satisfies the atomic credential regardless of the biometric one. 
The proof is in the Appendix~\ref{app:two_cred_proofs}.

\subsection{Necessary and Sufficient Condition}\label{sec:necessary_sufficient_success_condition}
\noindent 
We turn to the general case of an atomic credential that can also be lost or leaked. We identify a necessary and sufficient condition for a mechanism using an atomic credential and a biometric credential to achieve strictly greater success probability than a mechanism using only the atomic credential.
The property which we call \emph{asymptotic separability} means that there exists a threshold~$t$ such that the error rate is negligible, making the user and attacker distributions effectively separated.
\begin{definition}
A user distribution function~$f_U(s)$ and an attacker distribution function~$f_A(s)$ are \emph{asymptotically separable} if
\begin{equation*}
    \inf_{t}
    \min\!\left\{
    \frac{\FAR(t)}{1-\FRR(t)},\,
    \frac{\FRR(t)}{1-\FAR(t)}
    \right\}
    = 0.
\end{equation*}
\end{definition}
\emph{Asymptotic separability} is a sufficient condition:
\begin{proposition}\label{thm:suf_nec_cond_for_improve}
    Let~$c_1$ be an atomic credential with~$P^1_\text{safe} > 0$ and at least one of~$P^1_\text{leak},P^1_\text{loss} > 0$, $c_2$ be a biometric credential whose user distribution~$f_U(t)$ and attacker distribution~$f_A(t)$ are asymptotically separable and~$M$ be a mechanism using~$c_1$. Then, there exists a mechanism~$\bar{M}$ which is an \emph{AND} or \emph{OR} composition using~$c_1$ and~$c_2$, such that
    \begin{equation*}
        P_{\mathrm{success}}^{\bar{M}} > P_{\mathrm{success}}^{M}
    \end{equation*}
\end{proposition}
\noindent
\begin{proofsketch}
The \emph{AND} mechanism improves on~$M$ exactly when the ratio~$\FRR(t)/(1-\FAR(t))$ falls below a positive bound determined by the atomic credential’s fault probabilities, and the \emph{OR} mechanism when~$\FAR(t)/(1-\FRR(t))$ does.
Both bounds are strictly positive whenever the atomic credential has $P^1_\text{safe} > 0$ and at least one of $P^1_\text{leak}, P^1_\text{loss} > 0$.
Asymptotic separability states that one of these two ratios comes arbitrarily close to zero, so a threshold satisfying the corresponding bound exists. The vanishing ratio selects the composition.
\end{proofsketch}
\noindent
The proof is in the Appendix~\ref{app:two_cred_proofs}.

\emph{Asymptotic separability} is also a necessary condition:
\begin{proposition}\label{thm:nec_cond_for_improve}
    Let~$c_2$ be a biometric credential with user distribution~$f_U(t)$ and attacker distribution~$f_A(t)$. If for every atomic credential~$c_1$ with~$P^1_\text{safe} > 0$ and at least one of~$P^1_\text{leak},P^1_\text{loss} > 0$ there exists a threshold~$t$ and a mechanism~$\bar{M}$ formed as an \emph{AND} or \emph{OR} composition such that
    \begin{equation*}
    P^{\bar{M}}_{\text{success}}(t) > P^{M}_{\text{success}}.
    \end{equation*}
    Then the biometric credential~$c_2$ is asymptotically separable.
\end{proposition} 
\noindent
\begin{proofsketch}
Suppose the biometric credential is not asymptotically separable, so both~$\FRR(t)/(1-\FAR(t))$ and~$\FAR(t)/(1-\FRR(t))$ stay above some $\varepsilon > 0$ for every threshold.
The hypothesis quantifies over \emph{every} atomic credential. It must therefore hold for one whose leak and loss probabilities are small relative to its safe probability, so that both~$P^1_{leak}/(P^1_{safe}+P^1_{leak})$ and~$P^1_{loss}/(P^1_{safe}+P^1_{loss})$ fall below~$\varepsilon$.
No threshold can then satisfy either bound, so no composition improves on~$M$ for that credential, contradicting the hypothesis.
\end{proofsketch}
\noindent
The proof is in the Appendix~\ref{app:two_cred_proofs}.

We showed that asymptotic separability is necessary and sufficient for~$\bar{M}$ to achieve greater success probability than~$M$, provided the atomic credential has~$P^1_{safe} > 0$ and at least one of~$P^1_{leak}, P^1_{loss} > 0$.
We extend this to~$k$ atomic credentials.

First, every authentication mechanism~$M$ can be represented as a sum of products, i.e., a disjunctive normal form~(DNF)~\cite{Mendelson1997}. Then, we define a \emph{consolidated credential} of~$k$ atomic credentials as if it were itself a single atomic credential.

\begin{definition}
Let~$M$ be an authentication mechanism over~$k$ atomic credentials. The \emph{consolidated credential} of~$M$ is the single abstract credential whose availability to the user and attacker is determined by the outputs of~$M$ on their respective availability vectors~$\sigma^U,\sigma^A\in\{0,1\}^k$. The fault probabilities of the consolidated credential are thus
\begin{align*}
P^M_{\text{safe}}
&=
\Pr\left[M(\sigma^U)=1,\ M(\sigma^A)=0\right],\\
P^M_{\text{loss}}
&=
\Pr\left[M(\sigma^U)=0,\ M(\sigma^A)=0\right],\\
P^M_{\text{leak}}
&=
\Pr\left[M(\sigma^U)=1,\ M(\sigma^A)=1\right],\\
P^M_{\text{stolen}}
&=
\Pr\left[M(\sigma^U)=0,\ M(\sigma^A)=1\right].
\end{align*}
\end{definition}
\begin{proposition}\label{thm:suf_nec_cond_for_improve_k_atm}
    Let~$\{c_1,c_2,\ldots,c_k\}$ be a set of~$k$ independent atomic credentials,~$c_{k+1}$ be a biometric credential whose user distribution~$f_U(t)$ and attacker distribution~$f_A(t)$ are asymptotically separable and~$M$ be a mechanism using~$\{c_1,c_2,\ldots,c_k\}$ whose consolidated credential has~$P^M_\text{safe} > 0$ and at least one of~$P^M_\text{leak},P^M_\text{loss} > 0$. Then, there exists a mechanism~$\bar{M}$ using~$\{c_1,c_2,\ldots,c_k,c_{k+1}\}$ such that
    \begin{equation*}
        P_{\mathrm{success}}^{\bar{M}} > P_{\mathrm{success}}^{M}
    \end{equation*}
\end{proposition}
\begin{proofsketch}
The mechanism~$M$ reduces its~$k$ atomic credentials to a single consolidated credential, which is itself an atomic credential with~$P^M_{safe} > 0$ and at least one of~$P^M_{leak}, P^M_{loss} > 0$.
An asymptotically separable biometric credential therefore improves on it, as in the two-credential case.
\end{proofsketch}
\noindent
The proof is in the Appendix~\ref{app:two_cred_proofs}.

\begin{proposition}\label{thm:nec_cond_for_improve_k_atm}
    Let~$c_{k+1}$ be a biometric credential with user distribution~$f_U(t)$ and attacker distribution~$f_A(t)$. Suppose that for every set of~$k$ independent atomic credentials~$\{c_1,\ldots,c_k\}$ and every mechanism~$M$ over these credentials whose consolidated credential has~$P^M_\text{safe} > 0$ and at least one of~$P^M_\text{leak},P^M_\text{loss} > 0$, there exists a mechanism~$\bar{M}$ using~$\{c_1,\ldots,c_k,c_{k+1}\}$ such that
    \begin{equation*}
    P^{\bar{M}}_{\text{success}}(t) > P^{M}_{\text{success}}.
    \end{equation*}
    Then the biometric credential~$c_{k+1}$ must be asymptotically separable.
\end{proposition} 
\begin{proofsketch}
The mechanism~$M$ reduces its~$k$ atomic credentials to a single consolidated credential, which is itself an atomic credential with~$P^M_{safe} > 0$ and at least one of~$P^M_{leak}, P^M_{loss} > 0$.
Since~$\bar{M}$ improves on~$M$ for every such credential, the biometric credential must be asymptotically separable, as in the two-credential case.
\end{proofsketch}
\noindent
The proof is in the Appendix~\ref{app:two_cred_proofs}.

Since biometric credentials often exhibit a more common behavior~\cite{Slob2005,anil2004}, we introduce the stronger \emph{asymptotic dominance} condition to capture this property. Intuitively, asymptotic dominance means that one distribution function dominates the other in the tails of the distributions: for very low score values~$s$ the attacker distribution dominates the user distribution, and vice versa for very high values of~$s$. We prove that a mechanism~$\bar{M}$ that uses an \emph{asymptotically dominated} biometric credential and an atomic credential, achieves a greater success probability than that of a single atomic credential mechanism~$M$. We prove that this is a sufficient condition~(see Appendix~\ref{app:two_cred_proofs}). 

\section{Multiple Attempts}
\label{sec:multiple_auth_attempts}
\noindent
Real-world biometric mechanisms commonly allow a bounded number of attempts~\cite{Chen2023BrutePrint, typical_aut_attempts}. This raises the success probability of users and attackers alike, making the single attempt threshold suboptimal. We analyze such mechanisms and their optimal threshold~$(\S\ref{sec:equal_k_attempts})$. Beyond the mechanism's success probability, the expected number of user authentication attempts is a key metric. We therefore remove the bound and optimize the threshold at every attempt subject to constraints on each metric~$(\S\ref{sec:optimization_mul_attempts})$.

\subsection{Predefined Numbers of Attempts}\label{sec:equal_k_attempts}
\noindent
We first consider a mechanism that allows at most~$k$ attempts, and show how~$k$ affects the threshold and the success probability. The mechanism may use a different threshold~$t_j$ at every attempt~$j$. Denote by~$\mathbf{t}=(t_1,\ldots,t_k)$ the threshold vector. The mechanism fails if the user is rejected in all~$k$ attempts. Thus, the probability that the user is rejected at an arbitrary single attempt~$j$ is~$\FRR(t_j)$, and the probability that the user is accepted at least once is the probability he is not rejected in all~$k$ attempts
\begin{equation}\label{eq:user_auth_in_k}
    P_{\mathrm{user}}^{(k)}(\mathbf{t})=1-\prod_{j=1}^{k}\FRR(t_j).
\end{equation}
Mechanism success also requires rejecting the attacker at every attempt. Since the attacker is rejected at each attempt~$j$ with probability~$1-\FAR(t_j)$, the probability that the attacker is rejected in all~$k$ attempts is:~$\prod_{j=1}^{k}\left(1-\FAR(t_j)\right)$. The overall success probability is thus

\begin{equation}\label{eqn:success_multiple_attempts}
P_{\mathrm{success}}^{(k)}(\mathbf{t})
=
\left(
1-
\prod_{j=1}^{k}\FRR(t_j)
\right)
\prod_{j=1}^{k}
\left(1-\FAR(t_j)\right).
\end{equation}
Both the~$\FRR(t_j)$ and $\FAR(t_j)$ error rates are, by definition, lower or equal than~1, for every attempt~$j$ and threshold~$t_j$. The products of~$\FRR(t_j)$ and the products of $1-\FAR(t_j)$ are both monotonically decreasing functions with~$k$. As a result, for a fixed thresholds selection, increasing the attempts number~$k$ increases the user probability to be accepted, while reducing the probability of the attacker to be rejected.

\begin{figure}[t]
\centering
\begin{tikzpicture}
\begin{axis}[
    width=0.95\linewidth,
    height=0.52\linewidth,
    xlabel={Number of attempts, $k$},
    ylabel={Probability},
    xmin=1,
    xmax=10,
    ymin=0,
    ymax=1,
    xtick=data,
    grid=major,
    line width=1pt,
    mark size=1.6pt,
    legend style={
        at={(0.5,-0.34)},
        anchor=north,
        legend columns=3,
        draw=black,
        fill=white,
        font=\scriptsize
    }
]

\addplot[green!60!black, solid, mark=*]
table[x=k, y=P_success_max]
{livdet_fixed_prefix_far_frr_success_by_k.txt};
\addlegendentry{$P_{\mathrm{success}}^{\max}$}

\addplot[blue, dashed, mark=square*]
table[x=k, y=P_success_EER]
{livdet_fixed_prefix_far_frr_success_by_k.txt};
\addlegendentry{$P_{\mathrm{success}}(t_{\mathrm{EER}})$}

\addplot[red, densely dotted, mark=triangle*]
table[x=k, y=P_success_single_attempt_optimum]
{livdet_fixed_prefix_far_frr_success_by_k.txt};
\addlegendentry{$P_{\mathrm{success}}(t_{\mathrm{opt}}^{(1)})$}

\end{axis}
\end{tikzpicture}
\caption{Success probability with~$k$ attempts.}
\label{fig:Success_probability_by_k}
\end{figure}
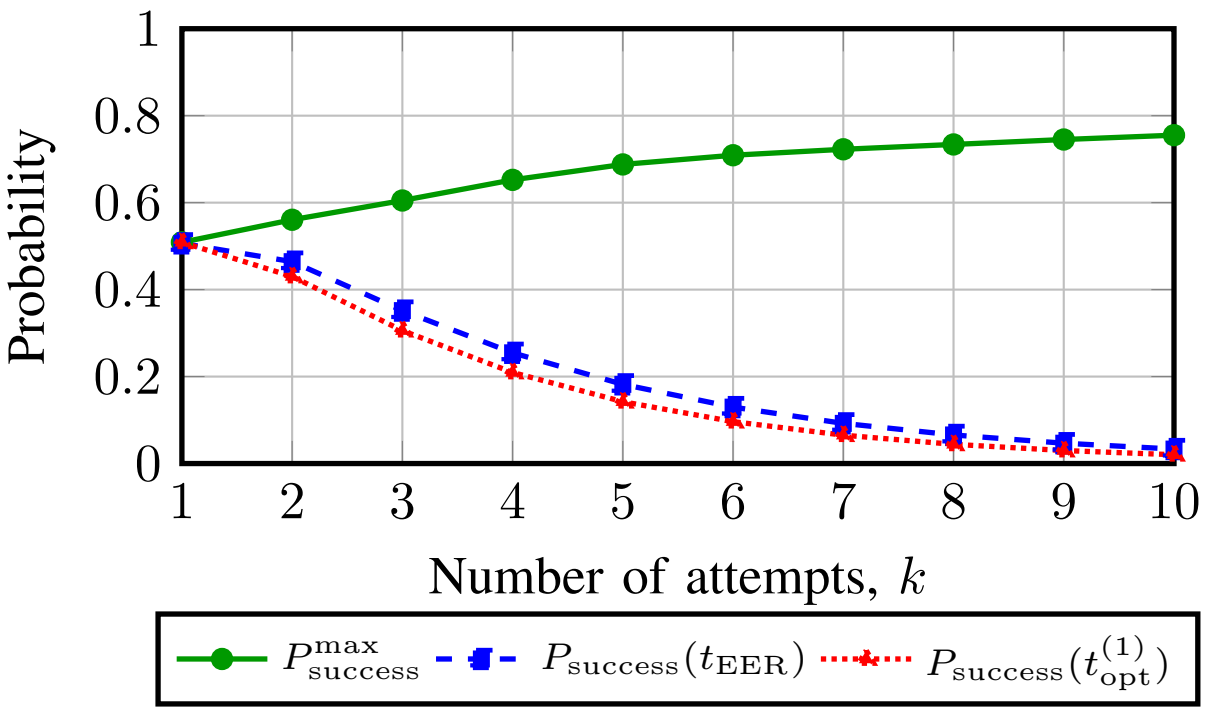

We evaluate such mechanisms using the LivDet2015 spoofing data.
We calculate the success probability~(Equation~\ref{eqn:success_multiple_attempts}) and compare three thresholds selections: (1)~the~\EER threshold reused for all~$k$ attempts, (2)~the single-attempt optimal threshold reused for all~$k$ attempts~$(\S\ref{sec:eval_single_cred})$, and (3)~threshold optimization over all~$k$ attempts, as shown in Figure~\ref{fig:Success_probability_by_k}. 

We find that reusing a single threshold in all~$k$ attempts reduces the mechanism’s success probability as the number of attempts increases.
At~$k=10$ the success probability falls to~$0.03$ when reusing the~\EER threshold and to~$0.02$ when reusing the single-attempt optimal threshold. 
This reduction indicates that when the threshold is fixed without regard to~$k$, the attacker is more likely to succeed in spoofing the biometric credential as the number of attempts increases. 
In contrast, the optimization reveals that, given~$k$, the optimal thresholds are equal across all~$k$ attempts, and that this threshold increases with~$k$.
The mechanism’s success probability therefore rises with~$k$, reaching~$0.75$ at~$k=10$ and converging to~1~(Figure~\ref{fig:unconstrained_success_convergence}). 

\pgfplotsset{compat=1.18}

\begin{figure}[t]
\centering
\begin{tikzpicture}
\begin{axis}[
    width=0.95\columnwidth,
    height=0.52\columnwidth,
    xlabel={Number of attempts, $k$},
    ylabel={Overall success probability},
    xmin=1, xmax=200,
    ymin=0, ymax=1.02,
    xtick={1,25,50,75,100,125,150,175,200},
    ytick={0,0.2,0.4,0.6,0.8,1},
    grid=major,
    legend style={
        at={(0.5,-0.33)},
        anchor=north,
        legend columns=1,
        draw=black,
        fill=white,
        font=\scriptsize
    },
    legend cell align=left
]

\addplot[
    blue,
    thick,
    mark=o,
    mark size=1.8pt,
    mark repeat=10,
    mark options={solid}
]
table[
    x=k,
    y=P_success_optimized
] {livdet_unconstrained_success_convergence.txt};
\addlegendentry{Optimized overall success}

\end{axis}
\end{tikzpicture}
\caption{Success probability under the optimal threshold for each number of attempts~$k$.}
\label{fig:unconstrained_success_convergence}
\end{figure}
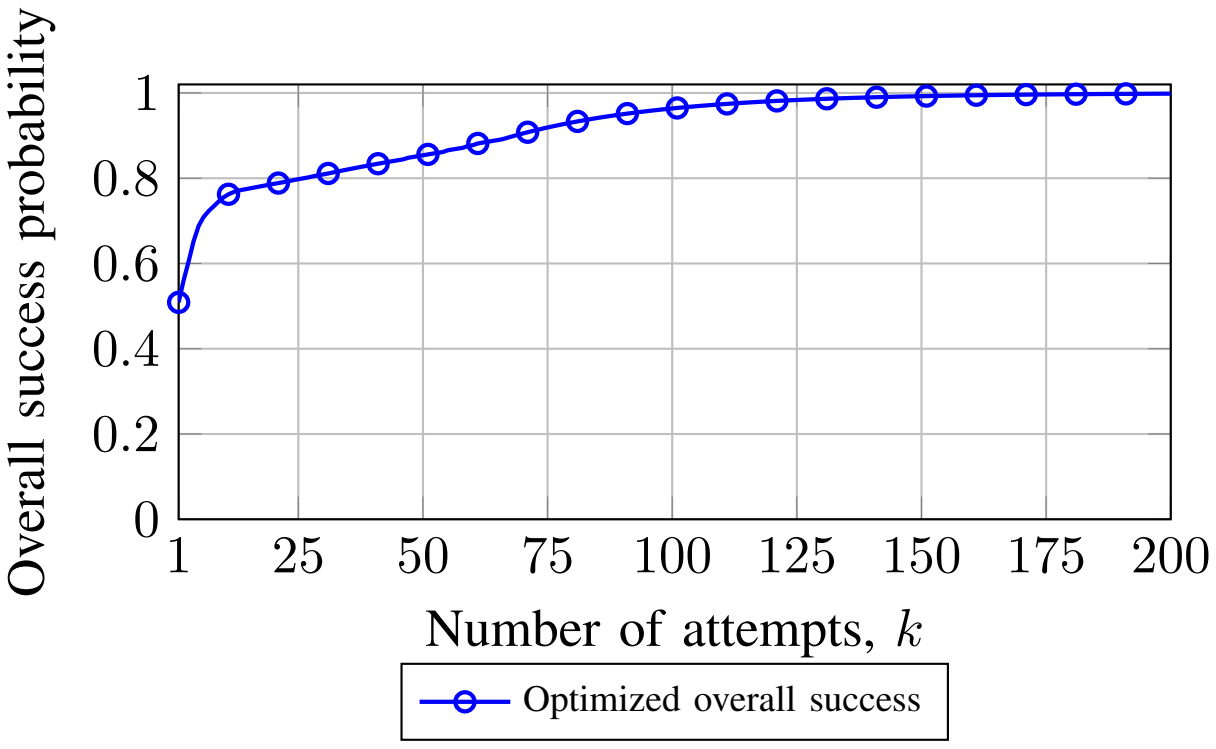

\subsection{Unbounded Number Of Attempts}\label{sec:optimization_mul_attempts}
\noindent
We identify two metrics that determine the security and usability of an authentication mechanism: (1)~the expected number of user authentication attempts, and (2)~the overall success probability. An inherent trade-off arises when optimizing these metrics: as the expected number of attempts grows, the overall success probability increases. 

Let~$N_U$ denote the attempt at which the mechanism first accepts the user. Under the assumption that attempts are independent, the user is rejected in attempts~$1,\ldots,j-1$ and accepted at attempt~$j$ with probability
\begin{equation}\label{eq:fist_success}
\Pr[N_U=j]
=
\left(
\prod_{i=1}^{j-1}\FRR(t_i)
\right)
\left(1-\FRR(t_j)\right).
\end{equation}
The expected number of attempts a user requires is therefore
\begin{equation}\label{eq:mean_attempts}
\mathbb{E}[N_U]
=
\sum_{j=1}^{\infty}
j
\left(
\prod_{i=1}^{j-1}\FRR(t_i)
\right)
\left(1-\FRR(t_j)\right).
\end{equation}

A mechanism that allows unbounded retries extends the threshold vector to~$\mathbf{t}=(t_1,t_2,\ldots)$. We consider two optimization problems over this vector.

First, we minimize the expected number of user authentication attempts given a lower bound on the success probability. Thus
\begin{equation*}
\begin{aligned}
\underset{\mathbf{t}}{\operatorname{minimize}}
\quad&
\mathbb{E}[N_U]
\text{, subject to }
P_{\mathrm{success}}(\mathbf{t})
\geq
P'.
\end{aligned}
\end{equation*}
Equivalently, the constraint is

\begin{equation*}
\left(
1-
\prod_{j=1}^{\infty}\FRR(t_j)
\right)
\prod_{j=1}^{\infty}
\left(1-\FAR(t_j)\right)
\geq
P'.
\end{equation*}
Without the constraint, this problem has a trivial solution: set every threshold to accept everything, and the user is always accepted on the first attempt, but so is the attacker. The constraint~$P'$ rules this out. 

At the optimum, the constraint holds with equality. Any solution with a strictly higher success probability could trade that slack for a more permissive threshold and a lower expected number of attempts. Thus, this optimization enforces a minimum security level while maximizing usability within it. 

We next maximize the mechanism's success probability subject to an upper bound~$\mu'$ on the expected number of user authentication attempts. Thus
\begin{equation*}
\begin{aligned}
\underset{\mathbf{t}}{\operatorname{maximize}}
\quad&
P_{\mathrm{success}}(\mathbf{t})
\text{, subject to }
\mathbb{E}[N_U]
\leq \mu'.
\end{aligned}
\end{equation*}
Substituting the success probability and the expected number of attempts gives
\begin{equation*}
\begin{aligned}
\underset{\mathbf{t}}{\operatorname{maximize}}
\quad&
\left(
1-\prod_{j=1}^{\infty}\FRR(t_j)
\right)
\prod_{j=1}^{\infty}\left(1-\FAR(t_j)\right)
\\
\text{subject to}
\quad&
\sum_{j=1}^{\infty}
j\left(\prod_{i=1}^{j-1}\FRR(t_i)\right)
\left(1-\FRR(t_j)\right)
\leq \mu'.
\end{aligned}
\end{equation*}
Here the constraint plays a different role as it might not affect the optimization: if the mechanism already accepts users within~$\mu'$ attempts on average using the unconstrained optimal thresholds, those thresholds remain unchanged. When the bound does take effect, the optimization enforces much lower thresholds than the unconstrained problem, leading to a reduction in the overall success probability, as we show next.

We evaluate both optimization problems on the spoofing attack data. We pick three representative values for each constraint, derived from the unconstrained optimization, which reaches a success probability of~$0.76$ at~$3.8$ expected attempts. First, we identify the optimal threshold selections that minimize the expected number of user authentication attempts, while requiring the mechanism's success probability to exceed~$P'$. This analysis shows that the expected number of user authentication attempts~$\mathbb{E}[N_U]$ grows with the success probability~$P'$: raising~$P'$ from~$0.6$ to~$0.75$ raises~$\mathbb{E}[N_U]$ from~$1.33$ to~$2.99$. In all cases, the mechanism's success probability indeed equals~$P'$~(Figure~\ref{fig:success_constraints_comparison}).

In the reverse direction, a system designer seeks to maximize the achievable success probability under a constraint on the expected number of attempts. Allowing a greater expected number of user authentication attempts~$\mathbb{E}[N_U]$ yields a higher success probability, rising from~$0.62$ at~$\mu'=1.5$ to~$0.71$ at~$\mu'=2.4$~(Figure~\ref{fig:mean_limits_comparison}).

Unlike the unconstrained problem~(\S\ref{sec:equal_k_attempts}), where a single threshold is optimal for all attempts, both constrained problems select a different threshold at every attempt. When minimizing the expected number of attempts, the thresholds rise gradually at first, giving users the opportunity to be accepted. As the mechanism approaches the bound, the thresholds grow stricter to accept only high-score samples until they reject every sample, denying the attacker any further opportunity. The attempt at which the mechanism approaches the bound grows with the constraint: from the third attempt at~$P'=0.6$ to the eighth at~$P'=0.75$. We evaluate the first~$k=15$ attempts, beyond which changes in the probabilities are negligible.

\pgfplotsset{compat=1.18}

\pgfplotsset{
    constraint axis/.style={
        width=\linewidth,
        height=0.53\linewidth,
        xlabel={Attempt},
        xmin=1, xmax=15,
        xtick={1,...,15},
        grid=major,
        mark size=2pt,
        legend style={
            at={(0.5,-0.38)},
            anchor=north,
            legend columns=3,
            draw=black,
            fill=white,
            font=\scriptsize
        },
        legend cell align=left
    },
    success axis/.style={
        constraint axis,
        ylabel={Success probability},
        ymin=0, ymax=1
    }
}

\begin{figure}[t]
\centering

\begin{subfigure}{\linewidth}
\centering
\begin{tikzpicture}
\begin{axis}[
    constraint axis,
    ylabel={Threshold},
    ymin=0, ymax=100
]

\addplot[black, thick, solid, mark=*, mark size=1pt, mark options={solid}]
table[x=Attempt, y=Threshold_0_6] {livdet_success_constraints_comparison.txt};

\addplot[black, thick, densely dotted, mark=*, mark size=1pt, mark options={solid}]
table[x=Attempt, y=Threshold_0_7] {livdet_success_constraints_comparison.txt};

\addplot[black, thick, dashed, mark=*, mark size=1pt, mark options={solid}]
table[x=Attempt, y=Threshold_0_75] {livdet_success_constraints_comparison.txt};

\end{axis}
\end{tikzpicture}
\caption{Selected thresholds.}
\label{fig:success_constraints_thresholds}
\end{subfigure}
\begin{subfigure}{\linewidth}
\centering
\begin{tikzpicture}
\begin{axis}[success axis]

\addplot[blue, thick, solid, mark=o, mark options={solid}]
table[x=Attempt, y=P_success_0_6] {livdet_success_constraints_comparison.txt};
\addlegendentry{$P'=0.6$}

\addplot[red, thick, densely dotted, mark=square, mark options={solid}]
table[x=Attempt, y=P_success_0_7] {livdet_success_constraints_comparison.txt};
\addlegendentry{$P'=0.7$}

\addplot[teal!70!black, thick, dashed, mark=triangle, mark options={solid}]
table[x=Attempt, y=P_success_0_75] {livdet_success_constraints_comparison.txt};
\addlegendentry{$P'=0.75$}

\end{axis}
\end{tikzpicture}
\caption{Mechanism success probability.}
\label{fig:success_constraints_probabilities}
\end{subfigure}

\caption{Minimal expected number of attempts subject to success probability bound.}
\label{fig:success_constraints_comparison}
\end{figure}
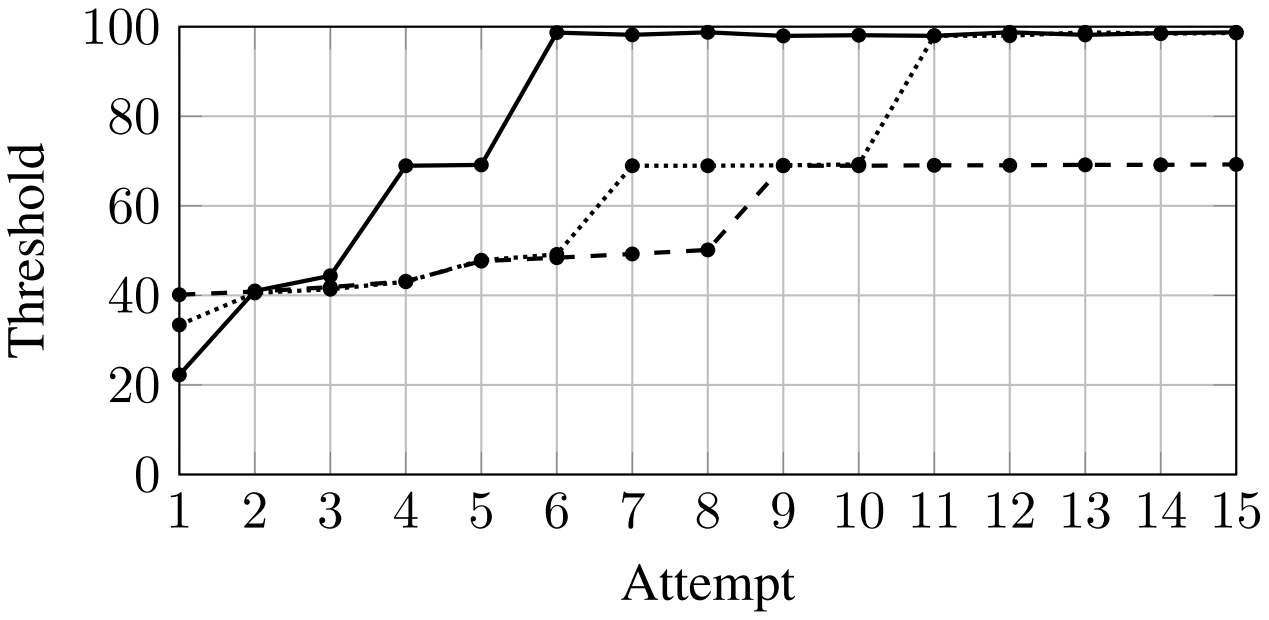
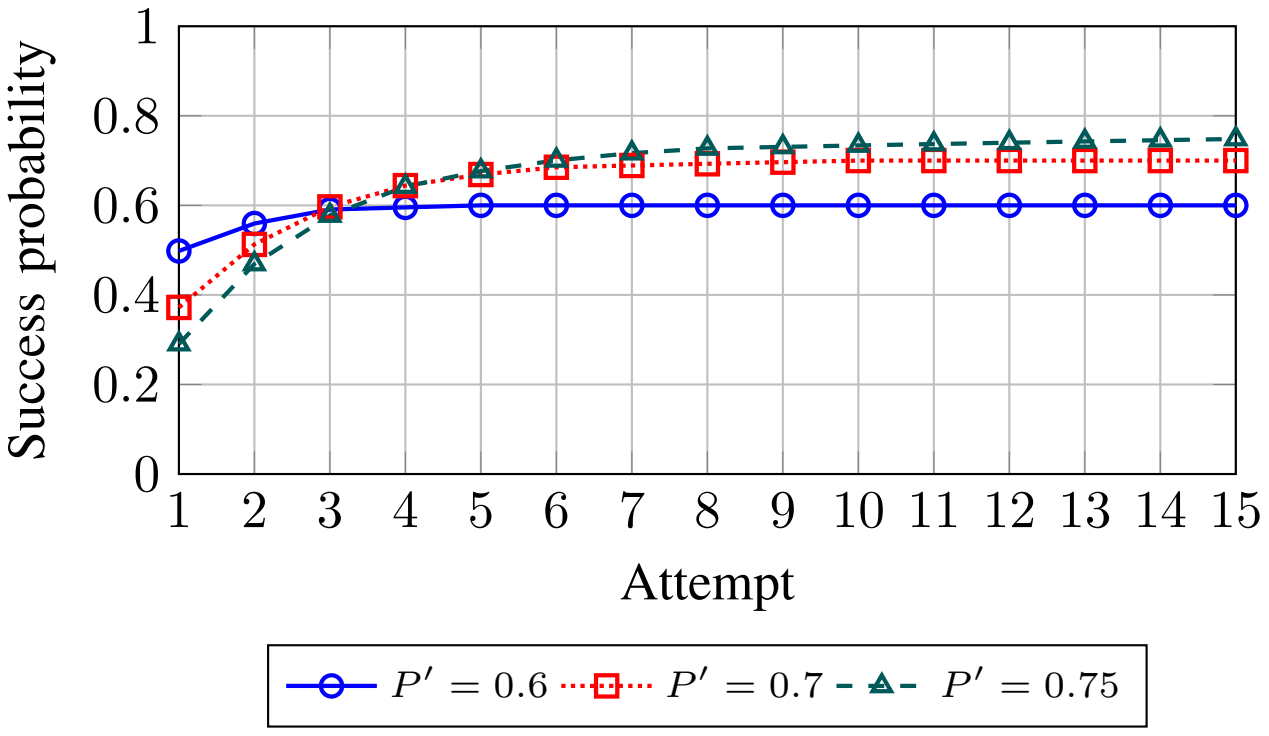


\begin{figure}[t]
\centering

\begin{subfigure}{\linewidth}
\centering
\begin{tikzpicture}
\begin{axis}[
    constraint axis,
    ylabel={Threshold},
    ymin=0, ymax=100
]

\addplot[black, thick, solid, mark=*, mark size=1pt, mark options={solid}]
table[x=Attempt, y=Threshold_1_5] {livdet_mean_limits_comparison.txt};

\addplot[black, thick, densely dotted, mark=*, mark size=1pt, mark options={solid}]
table[x=Attempt, y=Threshold_1_9] {livdet_mean_limits_comparison.txt};

\addplot[black, thick, dashed, mark=*, mark size=1pt, mark options={solid}]
table[x=Attempt, y=Threshold_2_4] {livdet_mean_limits_comparison.txt};

\end{axis}
\end{tikzpicture}
\caption{Selected thresholds.}
\label{fig:mean_limits_thresholds}
\end{subfigure}
\begin{subfigure}{\linewidth}
\centering
\begin{tikzpicture}
\begin{axis}[success axis]

\addplot[blue, thick, solid, mark=o, mark options={solid}]
table[x=Attempt, y=P_success_1_5] {livdet_mean_limits_comparison.txt};
\addlegendentry{$\mu'=1.5$}

\addplot[red, thick, densely dotted, mark=square, mark options={solid}]
table[x=Attempt, y=P_success_1_9] {livdet_mean_limits_comparison.txt};
\addlegendentry{$\mu'=1.9$}

\addplot[teal!70!black, thick, dashed, mark=triangle, mark options={solid}]
table[x=Attempt, y=P_success_2_4] {livdet_mean_limits_comparison.txt};
\addlegendentry{$\mu'=2.4$}

\end{axis}
\end{tikzpicture}
\caption{Mechanism success probability.}
\label{fig:mean_limits_probabilities}
\end{subfigure}

\caption{Maximal success probability subject to expected number of attempts bound.}
\label{fig:mean_limits_comparison}
\end{figure}
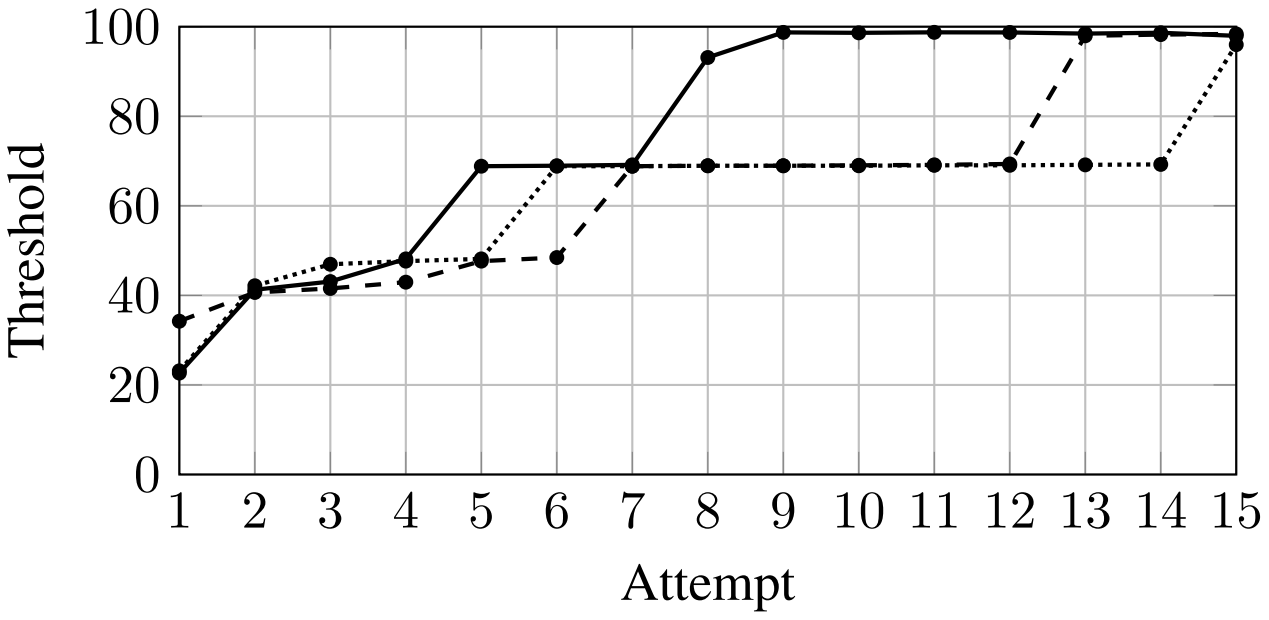
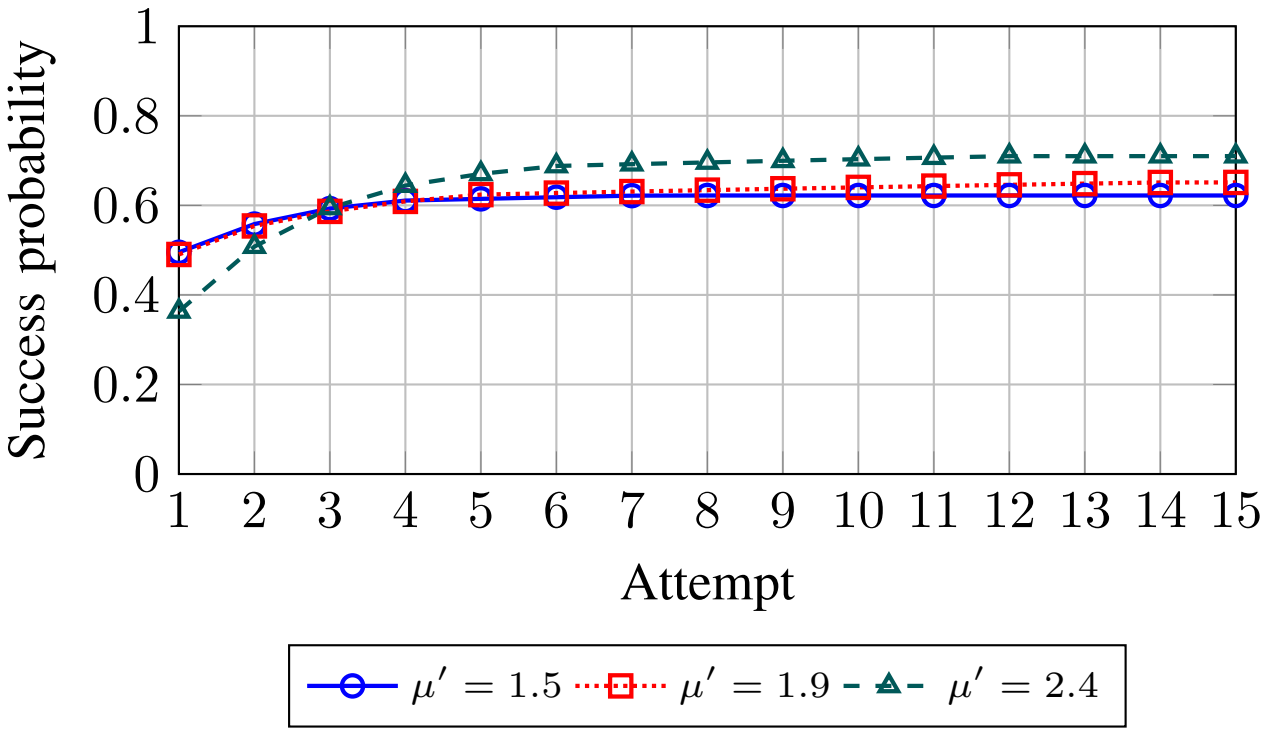

\section{Biometric Sensors Survey}
\label{sec:sensors_review}
\noindent
We review manufacturers' specifications of commercially available biometric sensors, spanning fingerprints, face, iris and palm.
We identify 32 device families from 21 manufacturers.

Of the 32 families, 23 make an in-sensor decision while the remaining 9 are capture only.
A capture-only sensor exposes the biometric sample or the matching score, which can facilitate hill-climbing attacks~\cite{Bringer2018PrivateByDesign} and creates privacy risks, as third parties may reuse the samples to identify users across services~\cite{FIDOPrivacyPrinciples}.
We therefore focus on the remaining 23 families.

These 23 families differ in how much control they give the integrator over the decision.
Only 2 of the 23 in-sensor decision families, comprising 6 individual models, allow setting a numeric match threshold.
The remaining families offer weaker methods that do not permit setting a specific threshold: a target error rate within a predetermined range, a discrete security level such as~1-5 or High/Medium/Low, or no threshold parameter at all.
In each case the integrator is left with a threshold the sensor derives internally and never exposes.

However, setting a threshold is necessary but not sufficient for optimization. 
Without the~\FAR and~\FRR functions the integrator cannot determine the error rates a threshold induces, and no manufacturer publishes these functions.
The detailed list is in Appendix~\ref{app:Bio_table}.

The practical consequence is that today's authentication mechanisms cannot optimize the match threshold they inherit.
In 21 of the 23 families we surveyed the threshold cannot be set at all, and in the remaining two it can be set but not informed, since the error-rate functions are not published.
To support threshold optimization, manufacturers should expose both the match threshold and the~\FAR and~\FRR functions that characterize it.
This would allow integrators to select thresholds according to their requirements, and as part of the other credentials used in the mechanism.

\section{Conclusion}\label{sec:conclusion}
\noindent
In a single-attempt mechanism using a biometric credential alone, optimizing the threshold yields only small improvements. But when the credential is combined with other credentials or used across multiple attempts, the optimal threshold depends on the mechanism and differs from the heuristic one. We characterize a condition under which adding a biometric credential always improves the mechanism’s success, and find that the optimal threshold depends on the number of allowed attempts. Simulating spoofing attacks, threshold optimization reduces the failure probability by~20-72\%, and increases the success probability by~$\times$25 over reusing the heuristic threshold across attempts.

However, our survey finds that only two device families allow setting a numeric match threshold, and none publishes the error-rate functions required to optimize. We therefore propose that manufacturers expose both, so integrators can deploy optimal mechanisms.

\section*{Acknowledgments}
This work was supported in part by research grants from Avalanche Foundation and from the Initiative for Cryptocurrencies and Contracts (IC3).
{
\raggedright
\emergencystretch=3em
\Urlmuskip=0mu plus 2mu\relax
\def\UrlBreaks{%
  \do\a\do\b\do\c\do\d\do\e\do\f\do\g\do\h\do\i\do\j\do\k\do\l\do\m
  \do\n\do\o\do\p\do\q\do\r\do\s\do\t\do\u\do\v\do\w\do\x\do\y\do\z
  \do\A\do\B\do\C\do\D\do\E\do\F\do\G\do\H\do\I\do\J\do\K\do\L\do\M
  \do\N\do\O\do\P\do\Q\do\R\do\S\do\T\do\U\do\V\do\W\do\X\do\Y\do\Z
  \do\0\do\1\do\2\do\3\do\4\do\5\do\6\do\7\do\8\do\9
  \do\/\do\-\do\.\do\_\do\?\do\&\do\=\do\#}

\appendices

\section{Uniformly Distributed Biometric Credentials}\label{app:uniform_biocred}
\noindent
\begin{figure}[t]
\centering

\pgfplotsset{
    uniformcase/.style={
        scale only axis,
        width=0.78\columnwidth,
        height=0.16\columnwidth,
        xmin=0, xmax=1,
        ymin=0, ymax=4.8,
        grid=major,
        ytick=\empty,
        ylabel={Density},
        ylabel style={font=\small},
        xticklabel style={font=\small}
    }
}

\begin{subfigure}{\columnwidth}
\centering
\begin{tikzpicture}
\begin{axis}[
    uniformcase,
    xtick={0,0.15,0.40,0.60,0.85},
    xticklabels={$0$,$a_1$,$a_2$,$u_1$,$u_2$},
    legend to name=uniformthreecaseslegend,
    legend columns=2,
    legend style={draw=black, fill=white}
]
\addplot[blue, thick, mark=none, const plot]
table [x=s, y=PU_case1] {uniform_three_cases.txt};
\addlegendentry{User}
\addplot[red, thick, mark=none, const plot]
table [x=s, y=PA_case1] {uniform_three_cases.txt};
\addlegendentry{Attacker}
\end{axis}
\end{tikzpicture}
\caption{Separated uniform PDFs.}
\label{fig:uniform_case1_pdf}
\end{subfigure}

\begin{subfigure}{\columnwidth}
\centering
\begin{tikzpicture}
\begin{axis}[
    uniformcase,
    xtick={0,0.20,0.40,0.65,0.85},
    xticklabels={$0$,$u_1$,$a_1$,$a_2$,$u_2$}
]
\addplot[blue, thick, mark=none, const plot]
table [x=s, y=PU_case2] {uniform_three_cases.txt};
\addplot[red, thick, mark=none, const plot]
table [x=s, y=PA_case2] {uniform_three_cases.txt};
\end{axis}
\end{tikzpicture}
\caption{The attacker range lies within the user range.}
\label{fig:uniform_case2_pdf}
\end{subfigure}

\begin{subfigure}{\columnwidth}
\centering
\begin{tikzpicture}
\begin{axis}[
    uniformcase,
    xlabel={Matching Score},
    xtick={0,0.15,0.40,0.65,0.85},
    xticklabels={$0$,$a_1$,$u_1$,$a_2$,$u_2$}
]
\addplot[blue, thick, mark=none, const plot]
table [x=s, y=PU_case3] {uniform_three_cases.txt};
\addplot[red, thick, mark=none, const plot]
table [x=s, y=PA_case3] {uniform_three_cases.txt};
\end{axis}
\end{tikzpicture}
\caption{Partial overlap of the distributions.}
\label{fig:uniform_case3_pdf}
\end{subfigure}

\smallskip
\ref*{uniformthreecaseslegend}

\caption{Three distinct cases of uniform attacker and user score distributions.}
\label{fig:uniform_three_cases}
\end{figure}
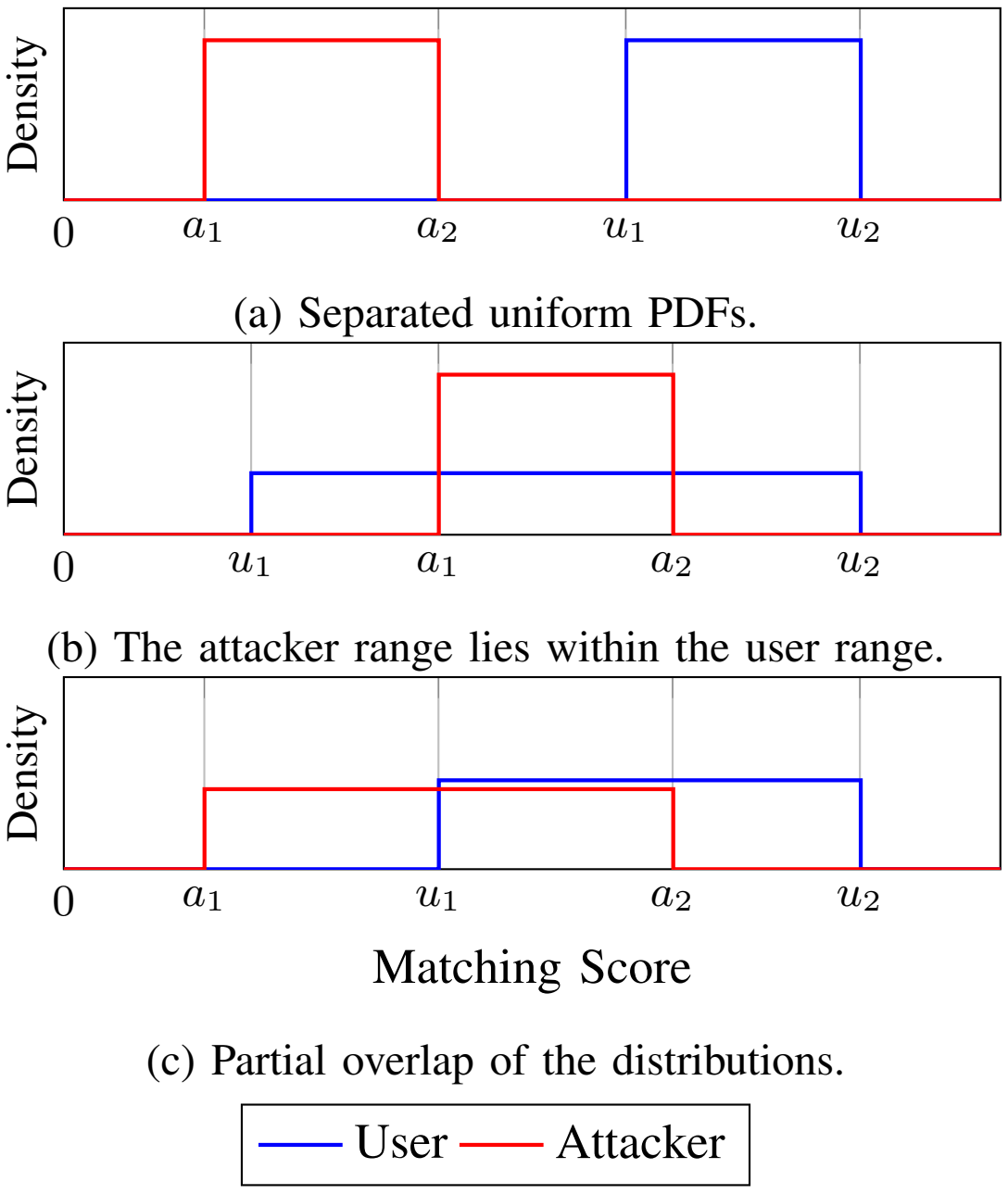

We derive the optimal threshold for a uniform distribution, which is a first-order approximation of the biometric credential distributions.
Denote by~$u_1$ and~$u_2$ the user's PDF bounds and by~$a_1$ and~$a_2$ the attacker's PDF bounds~(Figure~\ref{fig:uniform_three_cases}). The probability distribution functions for the user and the attacker are thus:
\begin{align*}
&f_U(s) = \frac{1}{u_2-u_1} \quad \text{for } u_1 \leq s \leq u_2 \text{ and}\\
&f_A(s) = \frac{1}{a_2-a_1} \quad \text{for } a_1 \leq s \leq a_2.
\end{align*}

The error metrics~\FAR and~\FRR are both functions of the match threshold~$t$ and given by Equations~\ref{eqn:FAR} and~\ref{eqn:FRR}. Thus:
\[
\FAR(t) = \int_{t}^{a_2} \frac{1}{a_2-a_1} ds =
\left\{
\begin{array}{ll}
1 & \text{if } t \le a_1 \\
\frac{a_2 - t}{a_2 - a_1} & \text{if } a_1 < t \le a_2 \\
0 & \text{if } t > a_2
\end{array}
\right.
\]
and
\[
\FRR(t) = \int_{u_1}^{t} \frac{1}{u_2-u_1} ds =
\left\{
\begin{array}{ll}
0 & \text{if } t \le u_1 \\
\frac{t - u_1}{u_2 - u_1} & \text{if } u_1 < t \le u_2 \\
1 & \text{if } t > u_2.
\end{array}
\right.
\]

For a biometric credential to be useful, users are expected to produce higher matching scores than attackers. Otherwise, the attacker would be more likely to produce scores that lead to successful authentication, rendering the biometric credential ineffective. Thus, we assume that~${a_2 < u_2}$. There are three distinct cases:

(1)~$a_2 < u_1$~(Figure~\ref{fig:uniform_case1_pdf}): In this case, the attacker and user distributions are \emph{separated}. For a mechanism with a single credential~$M^{\textit{single}}$, the mechanism's success probability is simply the probability that the credential is safe
\begin{equation}
    \label{eqn:safesuccess}
    P_{\text{success}}(M^{\text{single}}) = P_{{\text{safe}}}
\end{equation}
Any threshold~$a_2 \le t \le u_1$ yields zero~\FAR and~\FRR, and therefore achieves a mechanism success probability of~$1$.

(2)~$u_1 < a_1 < a_2 < u_2$~(Figure~\ref{fig:uniform_case2_pdf}): The attacker distribution bounds lie within the range of the user distribution bounds.
The success probability of the biometric credential is given by Equation~\ref{eqn:safe_prob}.
The~\FAR is one for any~$t \le a_1$ and zero for any~$t \ge a_2$.
Thus:
\begin{equation*}
P_{\text{success}}(t) = 
\begin{cases}
    0, & t \le a_1 \\
    (1 - \frac{a_2-t}{a_2-a_1})\cdot(1-\frac{t-u_1}{u_2-u_1}), & a_1 < t \le a_2\\
    1 - \frac{t-u_1}{u_2-u_1}, & a_2 < t \le u_2 \\
    0, & t > u_2.
\end{cases}
\end{equation*}

(3)~$a_1 < u_1 < a_2 < u_2$~(Figure~\ref{fig:uniform_case3_pdf}): The user and attacker distributions partially overlap.
We maintain the same approach as in case~(2) to calculate the probability of success. The~\FAR is one for any~$t \le a_1$ and zero for any~$t \ge a_2$, and the~\FRR is zero for any~$t \le u_1$ and one for any~$t \ge u_2$. Thus, in this case, we obtain five regions of the success probability function:
\begin{equation*}
P_{\text{success}}(t) = 
\begin{cases}
    0, & t \le a_1 \\
    1 - \frac{a_2-t}{a_2-a_1}, & a_1 < t \le u_1 \\
    (1 - \frac{a_2-t}{a_2-a_1})\cdot(1-\frac{t-u_1}{u_2-u_1}), & u_1 < t \le a_2\\
    1 - \frac{t-u_1}{u_2-u_1}, & a_2 < t \le u_2 \\
    0, & t > u_2.
\end{cases}
\end{equation*}

We analyze the probability of success in each interval. First, we show that~$P_{\text{success}}(t)$ is continuous. Since~$P_{\text{success}}(t)$ is continuous on each region of its piecewise definition, it remains only to check the boundary points. At each boundary point, the left-hand and right-hand limits of~$P_{\text{success}}$ coincide with~$P_{\text{success}}$ itself; therefore,~$P_{\text{success}}$ is continuous on its entire domain. Then, we find the optimal threshold that maximizes the mechanism's success probability in each region. The second and third regions of case~(2) are equivalent to the third and fourth regions of case~(3), thus we analyze them together. In case~(3), the success probability function is linearly increasing in $a_1 \le t \le u_1$, and therefore its maximum is achieved at the right boundary,~$t = u_1$. In both cases, the success probability is linearly decreasing on $a_2 \le t \le u_2$, and therefore its maximum is achieved at the left boundary,~$t = a_2$. Since~$t = u_1$ and~$t = a_2$ are the boundary points of the region where~\FAR and~\FRR are strictly between zero and one, the maxima of the adjacent regions are already included in this region. Therefore, it is sufficient to analyze the region where~$u_1 \le t \le a_2$ in case~(3) or~$a_1 \le t \le a_2$ in case~(2).
Thus, we find the global maximum by differentiating the success probability function in this region and comparing the resulting critical point with the boundary values.

We differentiate the success function and set it to zero.
We find that at~$t = \frac{a_1+u_2}{2}$ we get $\frac{d}{dt} P_{\text{success}}(t) = 0$ with
$\frac{d}{dt} P_{\text{success}}(t) > 0 \text{, for every } t \in (u_1, \frac{a_1+u_2}{2})$
and
$\frac{d}{dt} P_{\text{success}}(t) < 0 \text{, for every } t \in (\frac{a_1+u_2}{2}, a_2).$
Thus, the maximum point is at~$t_{\text{opt}} = \frac{a_1 + u_2}{2}$ if~$\frac{a_1+u_2}{2} \in [u_1, a_2]$ in case~(3) and~$\frac{a_1+u_2}{2} \in [a_1, a_2]$ in case~(2), with
\begin{equation*}
P_{\text{success}}(t_{\text{opt}}) = \frac{(a_1 - u_2)^2}{4 (a_1 - a_2) (u_1 - u_2)}.
\end{equation*}
Figure~\ref{fig:uniform_success_1_cred} illustrates this analysis.
The optimum shows that a wider attacker distribution, meaning a larger~$(a_2 - a_1)$, reduces the mechanism's success probability.

\begin{figure}[t]
\centering
\begin{tikzpicture}
\begin{axis}[
    scale only axis,
    width=0.8\columnwidth,
    height=0.42\columnwidth,
    xlabel={$t$},
    ylabel={$P_{\mathrm{success}}(t)$},
    grid=none,
    xmin=0, xmax=0.75,
    ymin=0, ymax=0.8,
    legend style={
        at={(0.98,0.98)},
        anchor=north east,
        fill=white,
        fill opacity=0.85,
        font=\scriptsize,
        text opacity=1,
        draw=black
    },
    xtick={0,0.05,0.30,0.375,0.42,0.70},
    xticklabels={$0$,$a_1$,$u_1$,$t_{\mathrm{opt}}$,$a_2$,$u_2$},
    ytick={0,0.7137},
    yticklabels={
        $0$
    }
]

\addplot[thick, myPurple, mark=none]
table [x=s, y=safe] {success_uniform_data.txt};

\addlegendentry{$P_{\mathrm{success}}(t)$}

\end{axis}
\end{tikzpicture}
\caption{Success probability as a function of the threshold.}
\label{fig:uniform_success_1_cred}
\end{figure}
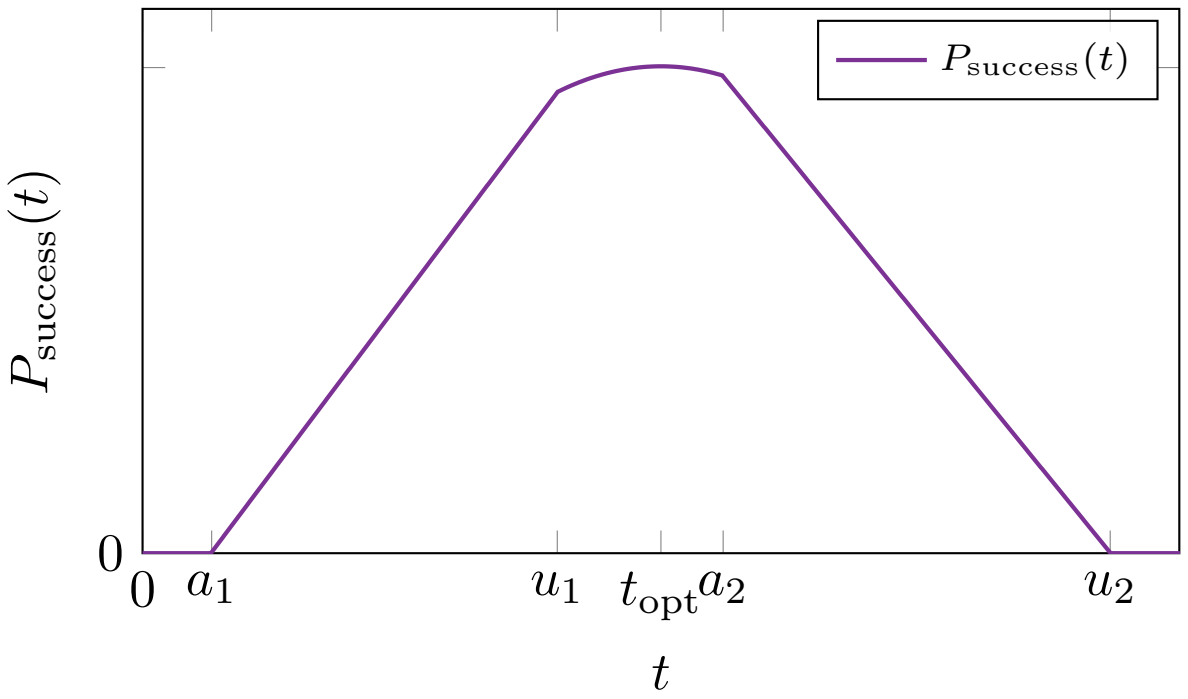

\begin{figure}[t]
\centering
\begin{tikzpicture}
\begin{axis}[
    scale only axis,
    width=0.7\columnwidth,
    height=0.5\columnwidth,
    xlabel={$\FRR$},
    ylabel={$\FAR$},
    grid=major,
    xmin=-0.05, xmax=1.05,
    ymin=-0.05, ymax=1.05,
    xtick={0,0.2,0.4,0.6,0.8,1},
    ytick={0,0.5,1},
    legend style={
        at={(0.98,0.98)},
        anchor=north east,
        fill=white,
        fill opacity=0.85,
        font=\scriptsize,
        text opacity=1,
        draw=black
    }
]

\addplot[thick, myPurple, mark=none]
table [x=FRR, y=FAR] {success_uniform_data.txt};
\addlegendentry{Asymmetric Curve}

\addplot[thick, dashed, black, mark=none]
table [x=FRR_sym, y=FAR_sym] {success_uniform_data.txt};
\addlegendentry{Symmetric Curve}

\addplot[only marks, mark=*, mark size=1.3pt, blue]
table [x=FRR_opt, y=FAR_opt] {success_uniform_data.txt};
\addlegendentry{Optimal Point}

\addplot[only marks, mark=*, mark size=1.3pt, red]
table [x=FRR_eer, y=FAR_eer] {success_uniform_data.txt};
\addlegendentry{\EER Point}

\addplot[only marks, mark=*, mark size=1.3pt, blue]
table [x=FRR_opt_sym, y=FAR_opt_sym] {success_uniform_data.txt};

\addplot[only marks, mark=*, mark size=1.3pt, red]
table [x=FRR_eer_sym, y=FAR_eer_sym] {success_uniform_data.txt};

\end{axis}
\end{tikzpicture}
\caption{\FAR vs. \FRR operating curves for the asymmetric and symmetric distributions in~(3) case, with optimal and~\EER points.}
\label{fig:FAR_FRR_uniform_1_cred}
\end{figure}
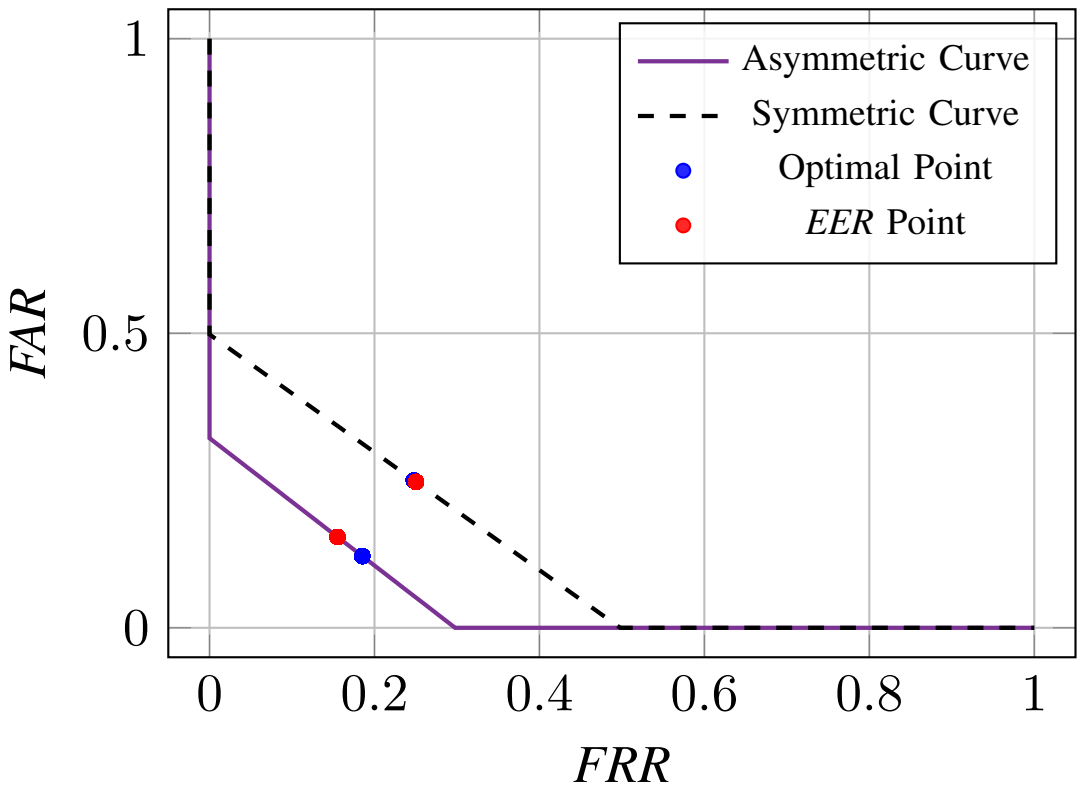

For the overlap case, if the condition is not satisfied, the maximum point is at the boundary of the interval, which is either~${t = u_1}$ or~${t = a_2}$. Thus
\begin{equation*}
P_{\text{success}}(t_{\text{opt}}) = \max\left\{\frac{u_1 - a_1}{a_2 - a_1}, \frac{u_2 - a_2}{u_2 - u_1}\right\}.
\end{equation*}
For the case where the attacker range lies within the user's range, if the condition is not satisfied the maximum point is at the lower boundary of the third interval, where~${t = a_2}$. Thus
\begin{equation*}
P_{\text{success}}(t_{\text{opt}}) = \frac{u_2 - a_2}{u_2 - u_1}.
\end{equation*}

The~\EER threshold is
\begin{equation*}
t_{\EER} = \frac{a_1 u_1 - a_2 u_2}{a_1 - a_2 + u_1 - u_2}.
\end{equation*}
When the attacker's range lies within the user's range, the optimal threshold lies in the boundary~${t = a_2}$ or inside the third interval~$t=\frac{a_1 + u_2}{2}$. These points are not equal to the~\EER and lead to different success probability. Similarly, in the overlap case, the optimal threshold lies in one of the boundaries~${t = u_1}$,~${t = a_2}$ or inside the third interval where~$t=\frac{a_1 + u_2}{2}$. Thus, in both cases, the optimal threshold generally differs from the~\EER. The two coincide only when the distributions are symmetric, when~${a_2 - a_1 = u_2 - u_1}$, as Figure~\ref{fig:FAR_FRR_uniform_1_cred} illustrates.

\section{Quadratic Distribution Optimal Threshold}\label{app:quad_opt_thr}
\noindent
We derive the coefficients of the quadratic distributions and the optimal threshold of a mechanism that uses a biometric credential with such distributions, as presented in~$(\S\ref{sec:quadratic_biocred})$.

Expressing the coefficients in terms of the roots and imposing the normalization condition gives
\begin{align*}
    &\alpha_1 \cdot \alpha_2 = \frac{c}{a} \rightarrow a = \frac{c}{\alpha_1 \cdot \alpha_2}. \\
    &\alpha_1 + \alpha_2 = -\frac{b}{a} \rightarrow b = - \frac{c \cdot (\alpha_1 + \alpha_2)}{\alpha_1 \cdot \alpha_2}. \\
    &\beta_1 \cdot \beta_2 = \frac{f}{d} \rightarrow d = \frac{f}{\beta_1 \cdot \beta_2}. \\
    &\beta_1 + \beta_2 = -\frac{e}{d} \rightarrow e = - \frac{f \cdot (\beta_1 + \beta_2)}{\beta_1 \cdot \beta_2}. \\
    &\int_{\alpha_1}^{\alpha_2} (a \cdot x^2+b \cdot x+c) dx = 1 \Rightarrow c = \frac{6 \cdot \alpha_1 \cdot \alpha_2}{(\alpha_1 - \alpha_2)^3}. \\
    &\int_{\beta_1}^{\beta_2} (d \cdot x^2+e \cdot x+f) dx = 1 \Rightarrow f = \frac{6 \cdot \beta_1 \cdot \beta_2}{(\beta_1 - \beta_2)^3}.
\end{align*}

To find the optimal threshold, we define the polynomial coefficients and the following function:
\begin{align*}
&q = 4, \\
&m = -(5\alpha_1 + \alpha_2 + \beta_1 + 5\beta_2),\\ 
&n = \alpha_1(3\alpha_2 + \beta_1 + 6\beta_2)
    - \alpha_2^2 + \alpha_2\beta_2 - \beta_1^2 + 3\beta_1\beta_2,\\
&\ell = \alpha_1\bigl(\beta_1^2 - 3\beta_2(\alpha_2 + \beta_1)\bigr)
       + \alpha_2^2 \beta_2,\\
&R(t) = -\frac{6 (t-\alpha_2)(t-\beta_1)\bigl(qt^3 + mt^2 + nt + \ell\bigr)}
     {(\alpha_1-\alpha_2)^3 (\beta_1-\beta_2)^3}.
\end{align*}
With these coefficients and function $R(t)$, the derivative of $P_{\text{success}}(t)$ is given by the following piecewise expression:
\begin{equation*}
\frac{dP_{\text{success}}}{dt} =
\begin{cases}
0, & t < \beta_1 \;\lor\; t > \alpha_2, \\

\dfrac{6 (t-\beta_1) (t-\beta_2)}{(\beta_1-\beta_2)^3},
& \beta_1 \le t \le \alpha_1, \\

R(t),
& \alpha_1 \le t \le \beta_2, \\

-\dfrac{6 (t-\alpha_1) (t-\alpha_2)}{(\alpha_1-\alpha_2)^3},
& \beta_2 \le t \le \alpha_2.
\end{cases}
\end{equation*}
In the second interval, the derivative has a single critical point at $t=\beta_{1}$. Since the derivative is strictly positive for all $t>\beta_{1}$, this point corresponds to a local minimum rather than a maximum. Similarly, in the fourth interval, the only critical point occurs at $t=\alpha_{2}$, and the derivative is strictly negative for all $t<\alpha_{2}$. Therefore, this interval contains no maximum either. We therefore turn to the third interval. In this region, the derivative is the product of a cubic polynomial and two linear factors. The linear factors vanish at~$t=\beta_{1}$ and~$t=\alpha_{2}$, both of which lie outside the third interval. Consequently, the existence of critical points within this interval depends solely on the cubic term. Solving this cubic reveals exactly one real root with the remaining two roots being complex.

Let
\begin{align*}
p &= 13\alpha_1^2 - 2\alpha_1(13\alpha_2 + \beta_1 - \beta_2) + 25\alpha_2^2 \\
  &\quad - 2\alpha_2(11\beta_1 + \beta_2) + 25\beta_1^2 - 26\beta_1\beta_2 + 13\beta_2^2, \\[4pt]
r &= 19\alpha_1^2 + 2\alpha_1(35\alpha_2 - 55\beta_1 + \beta_2) - 125\alpha_2^2 \\
  &\quad + 10\alpha_2(29\beta_1 - 11\beta_2) - (25\beta_1 - 19\beta_2)(5\beta_1 + \beta_2), \\[4pt]
w &= 19\alpha_1^3 + 3\alpha_1^2(17\alpha_2 - 43\beta_1 + 7\beta_2) \\
  &\quad + 3\alpha_1\bigl(-5(13\alpha_2^2 - 22\alpha_2\beta_1 + \beta_1^2) \\
  &\quad\quad - 14\beta_2(\alpha_2 + \beta_1) + 7\beta_2^2\bigr) \\
  &\quad + 125\alpha_2^3 - 165\alpha_2^2\beta_1 - 15\alpha_2^2\beta_2 - 165\alpha_2\beta_1^2 \\
  &\quad + 330\alpha_2\beta_1\beta_2 - 129\alpha_2\beta_2^2 + 125\beta_1^3 \\
  &\quad - 195\beta_1^2\beta_2 + 51\beta_1\beta_2^2 + 19\beta_2^3, \\[4pt]
D &= \sqrt{-p^3 + (\alpha_1 - \alpha_2 - \beta_1 + \beta_2)^2 r^2}, \\[4pt]
C &= \sqrt[3]{w + D}.
\end{align*}
The optimal threshold is then
\begin{equation*}
t_{\text{opt}} = \frac{1}{12}\left(C + \frac{p}{C} + \alpha_1 + 5\alpha_2 + 5\beta_1 + \beta_2\right).
\end{equation*}

\section{Two-Credential Interval Analysis}\label{app:two_cred_intervals}
\noindent
We analyze the success probability $P_{\text{success}}(t)$ by partitioning the threshold domain into five intervals.

The first interval, $t \le a_1$, corresponds to the case in which the threshold is lower than the minimum value of the attacker distribution. In this regime, the \FAR is equal to~1, while the \FRR is equal to~0. Consequently, the safe probability of the biometric credential is zero, and the success probability converges to $P^{1}_{\text{safe}}$. Since $P^{1}_{\text{safe}}$ is constant in this interval, no interior maximum exists.

The second interval, $a_1 < t \le u_1$, corresponds to the case in which the threshold lies between the minimum value of the attacker distribution and the minimum value of the user distribution. In this region, the \FAR decreases linearly as a function of~$t$, while the \FRR remains equal to~0. As a result, $P^2_{safe}$ and $P^2_{leak}$ of the biometric credential are $1-\FAR(t)$ and $\FAR(t)$, respectively. In this interval, $P_{\text{success}}(t)$ is a strictly increasing function, as its derivative is a constant positive value, and therefore the maximum is attained at the boundary point: $t_{\text{opt},2} = u_1$.

The third interval, $u_1 < t \le a_2$, corresponds to the case in which the threshold lies between the minimum value of the user distribution and the maximum value of the attacker distribution. In this region, both \FAR and \FRR vary linearly with~$t$, resulting in a success probability that is quadratic as a function of~$t$. Differentiating $P_{\text{success}}(t)$ yields a single critical point inside the interval,
\[
t_{\text{opt}}^\prime
=
\frac{
u_2 + a_2
- (a_2 - a_1)\,\dfrac{P^1_{\text{safe}} + P^1_{\text{leak}}}{P^1_{\text{leak}}}
}{2}
\]

Since this expression is valid only for the interval~$u_1 < t \le a_2$, the effective maximizer within this interval is obtained by clipping the optimum to the interval boundaries, as follows:
\[
t_{\text{opt},3}
=
\min\!\left(
a_2,\;
\max\!\left(u_1,\; t_{\text{opt}}^\prime\right)
\right).
\]
In particular, if~$t_{\text{opt},3} < u_1$, the maximum over this interval is  attained at~$t=u_1$, whereas if~$t_{\text{opt},3} > a_2$, the maximum is attained at~$t=a_2$. Evaluating the success probability at the user threshold~$t=u_1$ yields
\[
P_{\text{success}}(u_1)
=
P^1_{safe} + P^1_{leak}(1
- \frac{a_2 - u_1}{a_2 - a_1}).
\]
Since we are analyzing the overlapping case where~$u_1 > a_1$, it follows that
\[
P_{\text{success}}(u_1) > P^1_{safe}.
\]
This demonstrates that integrating the biometric credential strictly improves the mechanism’s success compared to using the atomic credential alone.

By examining the optimal point in this interval under \emph{AND} mechanism, we can deduce that as the variance of the attacker distribution increases, the optimal threshold $t_{\text{opt},3}$ shifts toward the lower boundry of the interval, $u_1$. Moreover, for an atomic credential with high safe values $P^1_{safe}$, and low leak values $P^1_{leak}$, the optimal threshold shifts toward the lower boundary as well. Thus, in such case, the success of the mechnaims becomes mainly dependent on the atomic credential. Conversely, an atomic credential with high leak values $P^1_{leak}$ and low safe values $P^1_{safe}$ causes the optimal threshold to shift toward the upper boundary of the interval, $a_2$. In this case, the success of the mechanism relies more heavily on the biometric credential.

The fourth interval,~$a_2 < t \le u_2$, corresponds to the case in which the threshold exceeds the maximum value of the attacker distribution. In this regime, the~\FAR is equal to~0, while the~\FRR increases linearly with~$t$. Consequently, $P_{\text{success}}(t)$ is a strictly decreasing function in this interval, and the maximum is attained at the boundary point
\[
t_{\text{opt},4} = a_2 .
\]

Finally, the fifth interval,~$t > u_2$, corresponds to the case in which the threshold exceeds the maximum value of the user and the attacker distributions, leaving the success probability equal to~0.

To determine the global optimal operating point, we compare all stationary points and boundary maxima obtained in the valid intervals. The optimal threshold is achieved in the third interval, where the attacker and user distributions overlap and the success function attains an interior maximum.

Substituting $t_{\text{opt}}=t_{\text{opt},3}$ into $P_{\text{success}}(t)$ yields
\begin{equation*}
P_{\text{success}}(t_{\text{opt},3})=
\frac{
\left(
a_2 P^1_{\text{safe}} - a_1 \big(P^1_{\text{safe}} + P^1_{\text{leak}}\big)
+ P^1_{\text{leak}}\, u_2
\right)^2
}{
4 P^1_{leak} (a_2 - a_1)(u_2 - u_1)
}.
\end{equation*}
We do similar analysis for the \emph{OR} mechanism. We find the probability of success for the \emph{OR} mechanism. Denote: 
\begin{multline*}
P_{\mathrm{success}}(t)=\\
\begin{cases}
0,
& t \le a_1 \\
\dfrac{t - a_1}{a_2 - a_1}\,(P^1_{safe} + P^1_{loss}),
& a_1 < t \le u_1 \\
\dfrac{t - a_1}{a_2 - a_1}\left[P^1_{safe} + P^1_{loss}\left(\dfrac{u_2 - t}{u_2 - u_1}\right)\right],
& u_1 < t \le a_2 \\
P^1_{safe} + P^1_{loss}\left(1 - \dfrac{t - u_1}{u_2 - u_1}\right),
& a_2 < t \le u_2 \\
P^1_{safe},
& t > u_2 .
\end{cases}
\end{multline*}

We illustrate the mechanism's success probability for both \emph{OR} mechanism in figure~\ref{fig:OR_mechanism_success} and \emph{AND} mechanism in Figure~\ref{fig:AND_mechanism_success}. The figure marks the optimal operating point and the~\EER point on each curve demonstrating significant improvement from~\EER using optimal threshold. Moreover, the figure shows that when integrating a biometric credential and determining the threshold~$t$ to~\EER, the integration reduces mechanism's success compared to using the atomic credential alone. However, by optimizing the threshold, the integration of the biometric credential improves the mechanism's success over using the atomic credential alone.  
By differentiating every interval and identifying the critical points, we found that the optimal threshold that leads to the maximum probability of success lies in the third interval where~$u_1 < t \le a_2$:
\[t_{\text{opt}} = \frac{a_1\cdot{P^1_{loss}} + u_2\cdot({P^1_{safe}} + {P^1_{loss}}) - P^1_{safe}\cdot u_1}{2{P^1_{loss}}}\]
And the maximum probability of success at this point is:
\[P_{\text{success}}(t_{\text{opt}}) = \frac{\big(a_1 {P^1_{loss}} - u_2 ({P^1_{safe}} + {P^1_{loss}}) + {P^1_{safe}} u_1\big)^2}
{4 {P^1_{loss}} (a_2 - a_1)(u_2 - u_1)}\]

we calculate the~\EER point and show that the optimal operating point $t_{\text{opt}}$ differs from the equal error rate (\EER) point $t_{\EER}$.
\[t_{\EER} = \frac{a_1 u_1 - a_2 u_2}{a_1 - a_2 + u_1 - u_2} \neq t_{\text{opt}}.\]

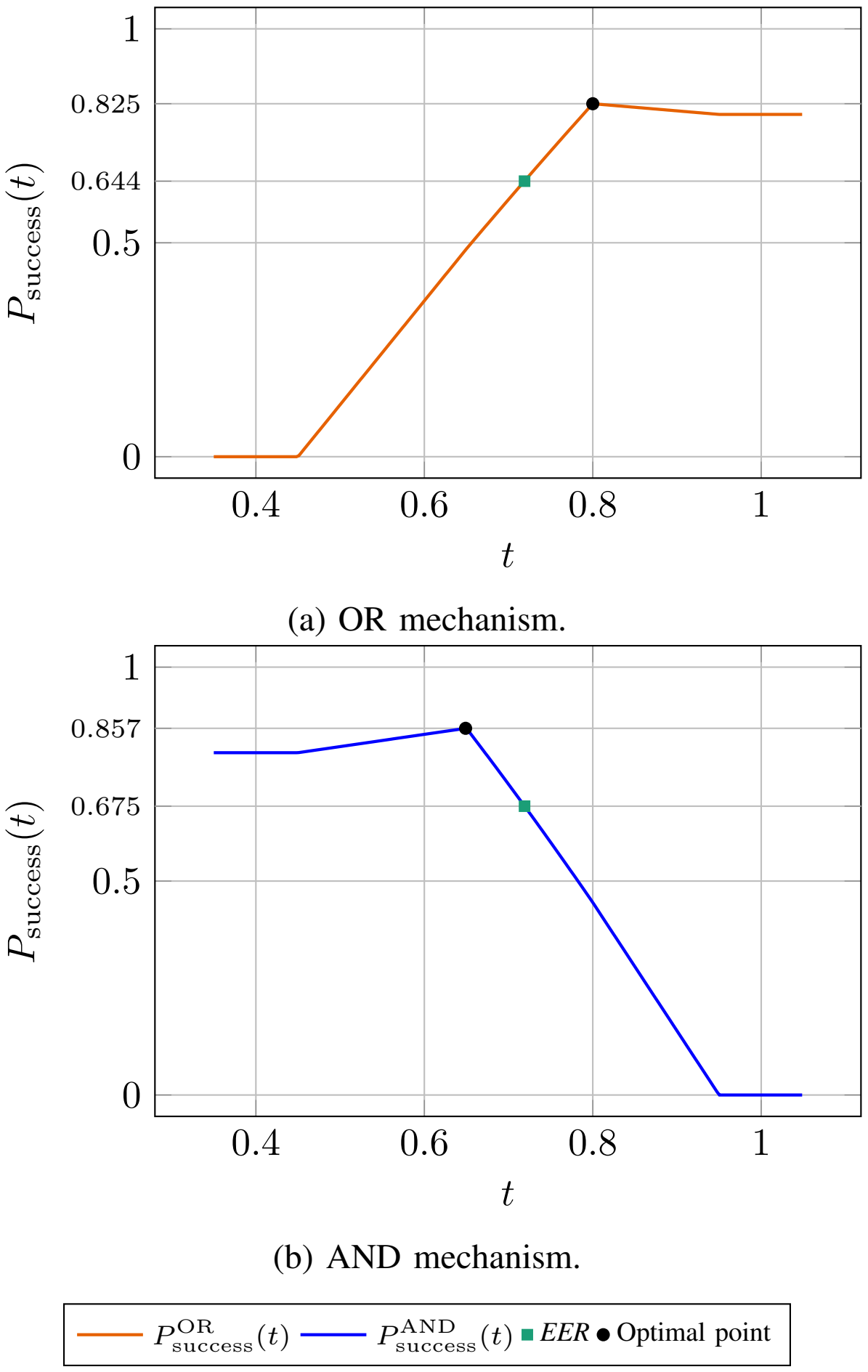
\begin{figure}[t]
\centering

\pgfplotsset{
    mechsuccessplot/.style={
        scale only axis,
        width=0.75\columnwidth,
        height=0.5\columnwidth,
        xlabel={$t$},
        ylabel={$P_{\mathrm{success}}(t)$},
        ymin=-0.05,
        ymax=1.05,
        grid=major,
        each nth point=2,
        filter discard warning=false,
    }
}

\pgfplotstableread{mechanism_1dis_1con_success_points.txt}{\successpoints}

\pgfplotstablegetelem{0}{P_opt_or}\of{\successpoints}
\edef\PoptOR{\pgfplotsretval}
\pgfplotstablegetelem{0}{P_or_eer}\of{\successpoints}
\edef\PeerOR{\pgfplotsretval}

\pgfplotstablegetelem{0}{P_opt_and}\of{\successpoints}
\edef\PoptAND{\pgfplotsretval}
\pgfplotstablegetelem{0}{P_and_eer}\of{\successpoints}
\edef\PeerAND{\pgfplotsretval}

\begin{subfigure}{\columnwidth}
\centering
\begin{tikzpicture}
\begin{axis}[
    mechsuccessplot,
    legend to name=biometricatomlegend,
    legend columns=4,
    legend style={draw=black, fill=white, font=\scriptsize},
    extra y ticks={\PeerOR,\PoptOR},
    extra y tick labels={$\PeerOR$,$\PoptOR$},
    extra y tick style={
        tick label style={font=\scriptsize},
        grid=major
    }
]

\addplot[thick, myOrange, mark=none]
table [x=T, y=P_or] {mechanism_1dis_1con_success_data.txt};
\addlegendentry{$P_{\mathrm{success}}^{\mathrm{OR}}(t)$}

\addlegendimage{thick, blue, mark=none}
\addlegendentry{$P_{\mathrm{success}}^{\mathrm{AND}}(t)$}

\addplot[only marks, mark=square*, mark size=1.3pt, myGreen]
table [x=T_eer, y=P_or_eer] {mechanism_1dis_1con_success_points.txt};
\addlegendentry{\EER}

\addplot[only marks, mark=*, mark size=1.5pt, black]
table [x=T_opt_or, y=P_opt_or] {mechanism_1dis_1con_success_points.txt};
\addlegendentry{Optimal point}

\end{axis}
\end{tikzpicture}
\caption{OR mechanism.}
\label{fig:OR_mechanism_success}
\end{subfigure}

\begin{subfigure}{\columnwidth}
\centering
\begin{tikzpicture}
\begin{axis}[
    mechsuccessplot,
    extra y ticks={\PeerAND,\PoptAND},
    extra y tick labels={$\PeerAND$,$\PoptAND$},
    extra y tick style={
        tick label style={font=\scriptsize},
        grid=major
    }
]

\addplot[thick, blue, mark=none]
table [x=T, y=P_and] {mechanism_1dis_1con_success_data.txt};

\addplot[only marks, mark=square*, mark size=1.3pt, myGreen]
table [x=T_eer, y=P_and_eer] {mechanism_1dis_1con_success_points.txt};

\addplot[only marks, mark=*, mark size=1.5pt, black]
table [x=T_opt_and, y=P_opt_and] {mechanism_1dis_1con_success_points.txt};

\end{axis}
\end{tikzpicture}
\caption{AND mechanism.}
\label{fig:AND_mechanism_success}
\end{subfigure}

\medskip
\pgfplotslegendfromname{biometricatomlegend}

\caption{Success probability as a function of the threshold for the OR and AND mechanisms composed of an atomic credential with state probabilities $P^{1}_{\mathrm{safe}} = 0.8$, $P^{1}_{\mathrm{loss}} = 0.05$, $P^{1}_{\mathrm{leak}} = 0.1$, $P^{1}_{\mathrm{theft}} = 0.05$, and a biometric credential.}
\label{fig:biometric_atomic_success}
\end{figure}

\section{Proofs for Two Credentials}\label{app:two_cred_proofs}
\noindent
We present the full proofs for the propositions presented in~$(\S\ref{sec:two_cred})$.

\medskip
\noindent
\textbf{Proposition~\ref{thm:no_improvement}.}
\begin{proof}
    The mechanism~$\bar{M}$ uses one atomic credential and one biometric credential under two possible compositions~(see~$\S\ref{sec:two_cred}$). An \emph{AND mechanism} has success probability described by Equation~\ref{eqn:andsuccess}, and an \emph{OR mechanism} has success probability described by Equation~\ref{eqn:orsuccess}. For both equations,~$P^2_{\text{safe}}(t)$ denotes the safe probability of the biometric credential as a function of the operating threshold~$t$. Since the state probabilities of the atomic credential satisfy~$P^1_\text{leak} =  P^1_\text{loss} = 0$, the success probability of~$\bar{M}$ reduces in both cases to
    \begin{equation*}
        P_{\text{success}}(t) = P^1_\text{safe} \cdot P^2_{\text{safe}}(t).
    \end{equation*}
    Each state probability of the biometric credential is strictly less than one; in particular,~$P^2_{\text{safe}}(t) \le 1$ for all values of~$t$. Therefore,~$P_{\text{success}}(t) \le P^1_\text{safe}$ and thus, adding a biometric credential does not produce a new mechanism~$\bar{M}$ whose success probability is greater than that of a single atomic credential mechanism.
\end{proof}

\medskip
\noindent
\textbf{Proposition~\ref{thm:suf_nec_cond_for_improve}.}
\begin{proof}
    The success probability of a mechanism comprising an atomic credential only is~$P^{1}_{\text{safe}}$~(Equation~\ref{eqn:safesuccess}). A biometric credential is characterized by four state probabilities, which are functions of~$t$: $P^{2}_{\text{safe}}(t)$, $P^{2}_{\text{loss}}(t)$, $P^{2}_{\text{leak}}(t)$, $P^{2}_{\text{theft}}(t)$. As previously presented in the model~$(\S\ref{sec:credentials})$, these probabilities are functions of~\FAR and~\FRR.
    \contprobabilities
    A mechanism~$\bar{M}$ using~$c_1$ and~$c_2$ has two possible compositions: an \emph{AND mechanism} with success probability described by Equation~\ref{eqn:andsuccess}, or an \emph{OR mechanism} with success probability described by Equation~\ref{eqn:orsuccess}. Thus, by placing the biometric credential in each configuration, we express the success probability of~$\bar{M}$ as a function of the operating threshold~$t$:
    \begin{align}
    &\ANDintegration \label{eqn:andineq}, \\
    &\ORintegration \label{eqn:orineq}.
    \end{align}
    We need to prove that there exists an operating threshold~$t$ such that
    $P^{\text{AND}}_{\text{success}}(t) > P^1_{\text{safe}}$ or $P^{\text{OR}}_{\text{success}}(t) > P^1_{\text{safe}}$.
    We plug Equation~\ref{eqn:andineq} into~$P^{\text{AND}}_{\text{success}}(t) > P^1_{\text{safe}}$ to achieve a sufficient condition for this inequality. Thus:
    \begin{align}
    &P^1_{\text{safe}} < (1-\FRR(t))\Big(P^1_{\text{safe}}+P^1_{\text{leak}}(1-\FAR(t))\Big) \iff \notag \\
    &\frac{P^{1}_{\text{safe}}}{P^{1}_{\text{safe}}+P^{1}_{\text{leak}}\cdot(1-\FAR(t))} < 1-\FRR(t)  \iff \notag \\
    &\FRR(t) < 1 - \frac{P^{1}_{\text{safe}}}{P^{1}_{\text{safe}}+P^{1}_{\text{leak}}\cdot(1-\FAR(t))} \iff \notag \\
    &\FRR(t) < \frac{P^{1}_{\text{leak}}\cdot(1-\FAR(t))}{P^{1}_{\text{safe}}+P^{1}_{\text{leak}}\cdot(1-\FAR(t))} \iff \notag \\
    &\frac{\FRR(t)}{1-\FAR(t)} < \frac{P^{1}_{\text{leak}}}{P^{1}_{\text{safe}}+P^{1}_{\text{leak}}\cdot(1-\FAR(t))}. \label{eqn:necessary term_1}
    \end{align}
    Division by~$(1-\FAR(t))$ in the fourth step is valid under the imposed constraint that~$P^{2}_\textit{safe}>0$, which implies~$\FAR<1$ and~$\FRR<1$.
    Since~$P^{1}_{\text{leak}}\cdot(1-\FAR(t)) \le P^{1}_{\text{leak}}$, a sufficient condition for the above inequality is
    \begin{equation}
        \label{eqn:FRRineq}
    \frac{\FRR(t)}{1-\FAR(t)} < \frac{P^{1}_{\text{leak}}}{P^{1}_{\text{safe}}+P^{1}_{\text{leak}}}
    \end{equation}

    Similarly, we plug Equation~\ref{eqn:orineq} into~$P^{\text{OR}}_{\text{success}}(t) > P^1_{\text{safe}}$, and deduce that this inequality holds when:
    \begin{equation}\label{eqn:necessary term_2}
        \frac{\FAR(t)}{1-\FRR(t)} < \frac{P^{1}_{\text{loss}}}{P^{1}_{\text{safe}}+P^{1}_{\text{loss}}\cdot(1-\FRR(t))}
    \end{equation}
    Division by~$(1-\FRR(t))$ is valid under the same imposed constraint that~$P^{2}_\textit{safe}>0$.
    Since $P^{1}_{\text{loss}}\cdot(1-\FRR(t)) \le P^{1}_{\text{loss}}$, a sufficient condition for the above inequality is
    \begin{equation}
        \label{eqn:FARineq}
        \frac{\FAR(t)}{1-\FRR(t)} < \frac{P^{1}_{\text{loss}}}{P^{1}_{\text{safe}}+P^{1}_{\text{loss}}}
    \end{equation}
    By the definition of asymptotic separability, there exists an operating threshold~$t$ such that 
    \begin{equation*}
    \inf_{t}
    \min\!\left\{
    \frac{\FAR(t)}{1-\FRR(t)},\,
    \frac{\FRR(t)}{1-\FAR(t)}
    \right\}
    = 0.
    \end{equation*}
    Equivalently, for all~$\varepsilon > 0$, there exists~$t$ such that either~$\frac{\FAR(t)}{1-\FRR(t)} < \varepsilon$ or~$\frac{\FRR(t)}{1-\FAR(t)} < \varepsilon$. Thus, we can choose~$\varepsilon$ that equals the right hand side of the sufficient condition where the \textsc{AND} mechanism is greater than~$M$~(Equation~\ref{eqn:FRRineq}) or the the right hand side where the~\textsc{OR} mechanism is greater than~$M$~(Equation~\ref{eqn:FARineq}). Hence, by definition of asymptotic separability we know that a~$t$ that satisfies the inequality exists. 
    More precisely, if \[\inf_{t}\frac{\FAR(t)}{1-\FRR(t)} = 0,\] 
    then the \textsc{OR} mechanism composition is preferable, whereas if \[\inf_{t}\frac{\FRR(t)}{1-\FAR(t)} = 0,\] then the \textsc{AND} mechanism composition is preferable. Therefore, a mechanism~$\bar{M}$ uses an asymptotically separable biometric credential and an atomic credential achieves a greater success probability than that of~$M$.
\end{proof}

\medskip
\noindent
\textbf{Proposition~\ref{thm:nec_cond_for_improve}.}
\begin{proof}
    Assume by contradiction that the biometric credential is not asymptotically separable. Then, there exists~$\varepsilon > 0$ such that for all~$t$ both~$\frac{\FAR(t)}{1-\FRR(t)} \ge \varepsilon$ and~$\frac{\FRR(t)}{1-\FAR(t)} \ge \varepsilon$. Since it is given that~$\bar{M}$ uses both credentials~$c_1$ and~$c_2$ and achieves a strictly greater success probability than an atomic credential mechanism~$M$, then there exists a threshold~$t$ such that either:~$P^{\text{AND}}_{\text{success}}(t) > P^1_{\text{safe}} \textit{ or }$ $P^{\text{OR}}_{\text{success}}(t) > P^1_{\text{safe}}$. Thus, for every atomic credential~$c_1$ necessarily either the inequality of \textsc{AND} mechanism holds~(Equation~\ref{eqn:necessary term_1}) or the inequality of \textsc{OR} mechanism holds~(Equation~\ref{eqn:necessary term_2}). In particular, these inequalities hold for an atomic credential with state probabilities~$P^{1}_{\text{safe}}, P^{1}_{\text{leak}}, P^{1}_{\text{loss}}$ such that
    \begin{equation*}
        \max\left\{\frac{P^{1}_{\text{leak}}}{P^{1}_{\text{safe}}}, \frac{P^{1}_{\text{loss}}}{P^{1}_{\text{safe}}}\right\} < \varepsilon.
    \end{equation*}
    Thus, for a mechanism~$\bar{M}$ comprising this atomic credential it holds that either
    \begin{equation*}
        \begin{aligned}
        &\frac{\FRR(t)}{1-\FAR(t)} < \frac{P^{1}_{\text{leak}}}{P^{1}_{\text{safe}}+P^{1}_{\text{leak}}\cdot(1-\FAR(t))} < \frac{P^{1}_{\text{leak}}}{P^{1}_{\text{safe}}} \textit{, or }\\
        &\frac{\FAR(t)}{1-\FRR(t)} < \frac{P^{1}_{\text{loss}}}{P^{1}_{\text{safe}}+P^{1}_{\text{loss}}\cdot(1-\FRR(t))} < \frac{P^{1}_{\text{loss}}}{P^{1}_{\text{safe}}}.
        \end{aligned}
    \end{equation*} 
    However, by the contradiction assumption that the biometric credential is not asymptotically separable it follows that for every threshold~$t$
    \begin{equation*}
        \begin{aligned}
            &\frac{\FRR(t)}{1-\FAR(t)} \ge \varepsilon > \frac{P^{1}_{\text{leak}}}{P^{1}_{\text{safe}}} \textit{, and } \\
            &\frac{\FAR(t)}{1-\FRR(t)} \ge \varepsilon > \frac{P^{1}_{\text{loss}}}{P^{1}_{\text{safe}}}.
        \end{aligned}
    \end{equation*} 
    This contradicts the fact that, for every atomic credential~$c_1$, the success probability of~$\bar{M}$ is strictly greater than that of~$M$, as presented in both Equation~\ref{eqn:necessary term_1} and Equation~\ref{eqn:necessary term_2}. Therefore, the biometric credential must be asymptotically separable.
\end{proof}

\medskip
\noindent
\textbf{Proposition~\ref{thm:suf_nec_cond_for_improve_k_atm}.}
\begin{proof}
    Let~$M$ be a mechanism using~$\{c_1,c_2,\ldots,c_k\}$. The mechanism~$M$ induces a reduction of the~$k$ credentials into a single consolidated credential. The consolidated credential of~$M$ is a single atomic credential with state probabilities~$P^M_\text{safe}>0$, and at least one of~$P^M_\text{leak}$, or~$P^M_\text{loss} > 0$. By Proposition~\ref{thm:suf_nec_cond_for_improve}, there exists a mechanism~$\bar{M}$ using the consolidated credential and the biometric credential that achieves greater success probability than that of the consolidated credential mechanism. Since the consolidated credential is equivalent to the original mechanism~$M$, it follows that there exists a mechanism~$\bar{M}$ using~$\{c_1,c_2,\ldots,c_k,c_{k+1}\}$ that achieves greater success probability than that of~$M$.
\end{proof}

\medskip
\noindent
\textbf{Proposition~\ref{thm:nec_cond_for_improve_k_atm}.}
\begin{proof}
    The mechanism~$M$ induces a reduction of the~$k$ credentials into a single consolidated credential. The consolidated credential of~$M$ is a single atomic credential with state probabilities~$P^M_\text{safe}>0$, and at least one of~$P^M_\text{leak},P^M_\text{loss} > 0$. Then,~$\bar{M}$ is a mechanism using the consolidated credential of~$M$ and the biometric credential. By Proposition~\ref{thm:nec_cond_for_improve}, the biometric credential must be asymptotically separable.
\end{proof}

Since biometric credentials often exhibit a more common behavior~\cite{Slob2005,anil2004}, we introduce an \emph{asymptotic dominancy} condition which captures this property. We prove that adding an \emph{asymptotically dominated} biometric credential can produce a new mechanism~$\bar{M}$ with higher success probability than that of a single atomic credential mechanism~$M$, and show it is a sufficient condition.
\begin{definition}
\label{def:asym_dominance}
A biometric credential with a user distribution function~$f_U(s)$ and an attacker distribution function~$f_A(s)$ are \emph{asymptotically dominated} if
\begin{equation*}
\begin{aligned}
&\forall c>0\;\exists t\; \text{s.t.}:\forall s \ge t: f_A(s)\le c\,f_U(s),\textit{ or} \\
&\forall c>0\;\exists t\; \text{s.t.}:\forall s \le t: f_U(s)\le c\,f_A(s).
\end{aligned}
\end{equation*}
\end{definition}

\begin{proposition}\label{thm:biometric-improves-security}
Let~$c_1$ be an atomic credential with~$P^1_\text{safe} > 0$ and at least one of~$P^1_\text{leak},P^1_\text{loss} > 0$, $c_2$ be a biometric credential whose user distribution~$f_U(t)$ and attacker distribution~$f_A(t)$ are asymptotically dominated and~$M$ be a mechanism using~$c_1$. Then, there exists a mechanism~$\bar{M}$ using~$c_1$,~$c_2$, such that
    \begin{equation*}
        P_{\mathrm{success}}^{\bar{M}} > P_{\mathrm{success}}^{M}
    \end{equation*}
\end{proposition}

\begin{proof}
The success probability of a mechanism comprising an atomic credential only is~$P^{1}_\textit{safe}$~(Equation~\ref{eqn:safesuccess}). A biometric credential is characterized by four state probabilities that are functions of~\FAR and~\FRR
\contprobabilities
We previously observed that a sufficient condition for producing a new mechanism with greater success is described by Equation~\ref{eqn:FRRineq} and Equation~\ref{eqn:FARineq}. Thus, we need to show that there exists an operating threshold $t$ such that either
\begin{equation*}
    \begin{aligned}
    &\frac{\FRR(t)}{1-\FAR(t)} < \frac{P^{1}_{\text{leak}}}{P^{1}_{\text{safe}}+P^{1}_{\text{leak}}} \textit{, or } \\
    &\frac{\FAR(t)}{1-\FRR(t)} < \frac{P^{1}_{\text{loss}}}{P^{1}_{\text{safe}}+P^{1}_{\text{loss}}}
    \end{aligned}
\end{equation*}
We expand left hand side of Equation~\ref{eqn:FRRineq}. 
\begin{equation*}
\frac{\FRR(t)}{1-\FAR(t)} = \frac{\int_{-\infty}^{t} f_U(s) ds}{\int_{-\infty}^{t} f_A(s) ds}
\end{equation*}
By Definition~\ref{def:asym_dominance}, since the biometric credential is asymptotically dominated, it follows that there exists an operating threshold~$t$ such that for every~$s \le t$, $f_U(s) \le c\cdot\,f_A(s)$. Therefore:
\begin{equation*}
\frac{\int_{-\infty}^{t} f_U(s) ds}{\int_{-\infty}^{t} f_A(s) ds} \le \frac{\int_{-\infty}^{t} c \cdot f_A(s) ds}{\int_{-\infty}^{t} f_A(s) ds} = c
\end{equation*}
This holds~$\forall c > 0,$; thus, we can choose~$c$ to equal the right hand side of~Equation~\ref{eqn:FRRineq} and satisfy the sufficient condition.
Similarly, we expand left hand side of Equation~\ref{eqn:FARineq}. 
\begin{equation*}
\frac{\FAR(t)}{1-\FRR(t)} = \frac{\int_{t}^{\infty} f_A(s) ds}{\int_{t}^{\infty} f_U(s) ds}
\end{equation*}
By Definition~\ref{def:asym_dominance}, since the biometric credential is asymptotically dominated, it follows that there exists an operating threshold~$t$ such that for every~$s \ge t,$ $f_A(s) \le c\cdot\,f_U(s)$. Therefore,
\begin{equation*}
\frac{\int_{t}^{\infty} f_A(s) ds}{\int_{t}^{\infty} f_U(s) ds} \le \frac{\int_{t}^{\infty} c \cdot f_U(s) ds}{\int_{t}^{\infty} f_U(s) ds} = c, \forall c > 0
\end{equation*}
We have showed that~$\forall c>0$ either~$\frac{\FAR(t)}{1-\FRR(t)} < c$ or $\frac{\FRR(t)}{1-\FAR(t)} < c$. Therefore, integrating an asymptotically dominated biometric credential with an atomic credential produces~$\bar{M}$ with greater success probability.
\end{proof}

This proof is non trivial, as the integration of an atomic credential mechanism with another atomic credential, does not necessarily produce a new mechanism with higher success probability. Moreover, we have shown that integrating a biometric credential into an atomic credential mechanism without adjusting the match threshold~$t$ may reduce the mechanism's success probability~$(\S\ref{sec:two_credentials_empirical_eval})$. Thus, Proposition~\ref{thm:suf_nec_cond_for_improve} and Proposition~\ref{thm:biometric-improves-security} emphasize the importance of adjusting the threshold when adding a biometric credential into an authentication mechanism.
The \emph{asymptotically dominated} condition reflects practical scenarios, as for very low score values~$s$ the attacker distribution dominates the user distribution, and vice versa for very high values of~$s$.

\section{Biometric Sensors Survey Table}\label{app:Bio_table}
\noindent
Table~\ref{tab:device_survey} shows all the commercially available devices we surveyed. Rows are grouped by threshold exposure, from devices permitting an arbitrary match threshold down to those exposing none, followed by the capture-only devices outside our scope. The~\emph{On-sensor} column indicates whether the device performs matching and emits an accept/reject verdict itself. The~\emph{Threshold exposure} column gives the mechanism, if any, by which an integrator may influence the decision boundary. Families from one manufacturer sharing a modality and threshold mechanism are listed on a single row, so the family counts in the group headings exceed the number of rows. Each entry cites the manufacturer documentation from which its classification was drawn.

\begin{table*}[t]
\centering
\caption{Surveyed biometric device families, grouped by threshold exposure.
On-sensor column indicates the device performs matching and emits an accept/reject
verdict itself. Families from one manufacturer sharing a modality and threshold
mechanism are listed on a single row.}
\label{tab:device_survey}
\setlength{\tabcolsep}{4pt}
\begin{tabular}{@{}llllll@{}}
\toprule
\textbf{Device family} & \textbf{Manufacturer} & \textbf{Modality} & \textbf{On-sensor} & \textbf{Threshold exposure} & \textbf{Ref.} \\
\midrule
\multicolumn{6}{@{}l}{\textit{Arbitrary match threshold (2 families, 6 models)}} \\
\midrule
{F18}, {SpeedFace-V5L}, {MultiBio700}, {SF100}, {F21} & ZKTeco & FP / face / palm & Yes & Numeric score & \cite{zkteco_threshold_manual,zkteco_speedface_v5l,zkteco_terminal_manual} \\
{DS-K1T342} series & Hikvision & Face / FP & Yes$^{\dagger}$ & Numeric score & \cite{hikvision_dsk1t342,hikvision_isapi} \\
\midrule
\multicolumn{6}{@{}l}{\textit{Target error rate (2 families)}} \\
\midrule
{EF-45}, {EF-45N}, {EF-45NC}, {EF-45}~{AC} & CMITech & Iris / face & Yes & {FMR} $10^{-5}$--$10^{-14}$ & \cite{cmitech_ef45} \\
{MorphoAccess} {SIGMA} Lite/Lite+/Wide/Extreme & IDEMIA & FP / face & Yes & {FAR} 1\%--$10^{-7}$\% & \cite{idemia_morphoaccess_sigma,idemia_sigma_lite} \\
\midrule
\multicolumn{6}{@{}l}{\textit{Discrete security level (12 families)}} \\
\midrule
{R307} / {AS608}, {R503}, {R502-A} & Hangzhou Grow & FP & Yes & Level 1--5 & \cite{grow_r307,grow_r503,grow_r502a} \\
{ID809} ({SEN0348} / {SEN0359}) & DFRobot & FP & Yes & Level 1--5 & \cite{dfrobot_id809} \\
{NAC-3000}, Fingkey Access & NITGEN & FP & Yes & Level 1--9, per mode & \cite{nitgen_nac3000} \\
{FIM5360} / {FIM6060} / {FIM5260} / {FIM4060} & NITGEN & FP & Yes & Level, per user & \cite{nitgen_fim5360} \\
{AC-7000} & Union Community & Face / FP & Yes & Level 1--9, per mode & \cite{virdi_ac7000} \\
{ID} {F450} / {F455} & RealSense & Face & Yes & High/Med/Low & \cite{realsense_id} \\
{BioStation}~3, {FaceStation}~{F2} & Suprema & Face / FP & Yes & Level, not enumerated & \cite{suprema_biostation3,suprema_facestationf2} \\
{SFM} Slim, {SFM5500} & Suprema & FP & Yes & {FAR} values, per user & \cite{suprema_uf_protocol,suprema_sfm5500} \\
\midrule
\multicolumn{6}{@{}l}{\textit{No threshold parameter (7 families)}} \\
\midrule
{GT-521F32} / {GT-521F52} & ADH-Tech & FP & Yes & None & \cite{adhtech_gt521f} \\
{BM-Lite} ({SafeTouch}) & Fingerprint Cards & FP & Yes & None & \cite{fpc_bmlite} \\
{IriShield} {MK}~2120{U} / {UL} & IriTech & Iris & Yes & Not documented & \cite{iritech_irishield} \\
{FVA-U4ST} & mofiria & Finger vein & Yes & Not documented & \cite{mofiria_fvau4st} \\
{iCAM7000} series & Iris ID & Iris & Mode-dep.$^{\ddagger}$ & Not documented & \cite{irisid_icam7000} \\
{PalmSecure} {ID} Match & Fujitsu & Palm vein & Yes & Not documented & \cite{fujitsu_idmatch} \\
{IXM} {TITAN} / {TOUCH}~2 / {TFACE} & Invixium & Face / FP / vein & Yes & Unverified & \cite{invixium_ixm} \\
\midrule
\multicolumn{6}{@{}l}{\textit{Capture only --- outside scope (9 families)}} \\
\midrule
{DigitalPersona} 4500 & HID Global & FP & No & Host: numeric & \cite{hid_digitalpersona4500,hid_uareu_sdk} \\
Hamster Pro 20 ({HU20}) & SecuGen & FP & No & Host: score 0--199 & \cite{secugen_hamsterpro20,secugen_fdx_sdk} \\
{BioMini} Slim~2 & Suprema & FP & No & Host {SDK} & \cite{suprema_biominislim2} \\
{ZK9500} / {SLK20R} & ZKTeco & FP & No & Host {SDK} & \cite{zkteco_slk20r} \\
{MFS100} & Mantra Softech & FP & No & Host {SDK} / {RD} service & \cite{mantra_mfs100} \\
{PalmSecure}-{F} {Pro}+ & Fujitsu & Palm vein & No & Host library & \cite{fujitsu_fproplus} \\
{H-1} ({PC-KCA100}/{110}) & Hitachi & Finger vein & No & Host engine & \cite{hitachi_h1} \\
{BMT-20} & CMITech & Iris & No & Host {SDK} & \cite{cmitech_bmt20} \\
{SEN0626} & DFRobot & Face & No matcher & n/a$^{\S}$ & \cite{dfrobot_sen0626} \\
\bottomrule
\end{tabular}

\vspace{2pt}
$^{\dagger}$Self-deciding only in Terminal Authentication Mode; in Reader
Authentication Mode the decision is delegated to an upstream controller.
$^{\ddagger}$On-device matching is one of three selectable operating modes.
$^{\S}$Face detection only: no template store and no identity decision.
\end{table*}

\end{document}